\documentclass[aps,prl,twocolumn,superscriptaddress,amsmath,amssymb,floatfix]{revtex4-2}

\usepackage{graphicx}
\usepackage{bm}
\usepackage{mathtools}
\usepackage{hyperref}
\hypersetup{colorlinks=true, linkcolor=blue, citecolor=blue, urlcolor=blue}

\newcommand{\Tr}{\mathrm{Tr}\,}
\newcommand{\CP}{\mathbb{CP}}
\newcommand{\Gr}{\mathrm{Gr}}
\newcommand{\Pic}{\mathrm{Pic}}
\newcommand{\BZ}{\mathrm{BZ}}

\begin{document}

\title{Beyond Chern Numbers: Algebro-Geometric Rigidity of Bloch Wavefunctions}

\author{Yusuke Imai}
\email[Corresponding author. Email: ]{93imaiyusuke@gmail.com}
\affiliation{Department of Electrical and Computer Engineering, Aarhus University, Finlandsgade 22, 8200 Aarhus N, Denmark}

\date{\today}

\begin{abstract}
Without symmetry constraints, an isolated 2D band is classified topologically by its Chern number $C$. For single-site $N$-state bands, we derive \emph{algebro-geometric rigidity} of minimal-spread states on the Brillouin-zone elliptic curve. By Riemann--Roch, $d=|C|=1$ forbids $K=1$ with metric blow-up; $d\ge 2$ admits orbital ranks $2\le r\le\min(N,d)$, Wronskian index $rC$, and positive splitting cost ($r\ge 3$). At $d=2$, states show antipodal locking without inversion and $4$ dark momenta. Complete $r=d\ge 3$ bands yield $d^2$ torsion vortices ($9$ Hesse vortices and Atiyah stability at $d=3$).
\end{abstract}

\maketitle

\emph{Introduction.}---Topological band theory classifies Bloch bundles over the Brillouin zone ($\BZ$) by invariants preserved under smooth deformations~\cite{Hasan2010,Qi2011}. In two dimensions (2D), flat-band superfluidity, fractional Chern insulators (FCIs), optical sum rules, and Marzari--Vanderbilt Wannier localization also depend on the quantum geometric tensor $\mathcal{Q}_{\mu\nu}(\mathbf{k}) = \langle \partial_\mu u(\mathbf{k}) | [1 - P(\mathbf{k})] | \partial_\nu u(\mathbf{k}) \rangle = g_{\mu\nu}(\mathbf{k}) + \frac{i}{2}\Omega_{\mu\nu}(\mathbf{k})$ of the band projector $P(\mathbf{k}) = |u(\mathbf{k})\rangle\langle u(\mathbf{k})|$~\cite{Provost1980,Marzari1997,Souza2000,Torma2022,Onishi2024}. Positive-semidefiniteness of $\mathcal{Q}$ implies $\Tr_{h} g(\mathbf{k}) \ge |\Omega(\mathbf{k})|$ [with $\Omega(\mathbf{k}) \equiv \Omega_{xy}(\mathbf{k}) = 2\,\mathrm{Im}\langle\partial_{k_x}u|(1-P)|\partial_{k_y}u\rangle = -i\Tr(P[\partial_{k_x}P,\partial_{k_y}P])$ and $C \equiv (2\pi)^{-1}\int_{\BZ}\Omega(\mathbf{k})\,d^2k \in \mathbb{Z}$] for any unimodular metric $h_{\mu\nu}$, bounding the dimensionless quantum weight from below:
\begin{equation}
  K \equiv \frac{1}{2\pi}\int_{\BZ} h^{\mu\nu} g_{\mu\nu}(\mathbf{k})\sqrt{\det h}\, d^2k \;\ge\; |C|.
  \label{eq:K_bound}
\end{equation}
Bands saturating Eq.~\eqref{eq:K_bound} for fixed $h_{\mu\nu}$ ($\Tr_h g = |\Omega|$, termed ``ideal'' here, allowing isolated branch points, whereas ``K\"ahler'' often requires an immersion) have been studied primarily as lattice analogs of continuum Landau levels~\cite{Roy2014,Claassen2015,Wang2021,Mera2021a,Mera2021b,Mera2024,Ledwith2022,Ledwith2023,Liu2025,Bouhon2023,Jankowski2025,Hashimoto2026,Zhao2026}.

Consider a 2D Bravais lattice with $N$ internal states on a single Wyckoff site per unit cell (ultracold-atom hyperfine levels~\cite{Wu2016,Yi2023}, single-pillar photonic-crystal multipoles~\cite{Gianfrate2020,Yin2020}, or single-ion $d/f$ orbitals), where $\hat{\mathbf{r}}$ is cell-diagonal and $P(\mathbf{k}+\mathbf{G}) = P(\mathbf{k})$ is periodic. Because an $N$-component Bloch state $|u(\mathbf{k})\rangle = (u_1(\mathbf{k}), \dots, u_N(\mathbf{k}))^T$ is defined up to a $U(1)$ phase, each $\mathbf{k}$ specifies a point $\Phi(\mathbf{k}) = [u_1(\mathbf{k}) : \dots : u_N(\mathbf{k})] \in \CP^{N-1}$. Its image defines the \emph{Bloch-state image} $\Phi(\BZ) \subset \CP^{N-1}$. Generic bands deform $\Phi(\BZ)$ freely as a smooth real surface, whereas ideal geometry ($K = |C|$) makes $\Phi$ an algebraic morphism with $\deg\Phi^*\mathcal{O}(1) = d = |C|$ (using the conjugate complex structure for $C < 0$; the image curve has lower degree when multiply covered), constraining whether distinct momenta can take distinct internal states. In a three-state space ($N=3$, $\CP^2$), $|C|=1$ admits no smooth ideal map; $|C|=2$ maps $2{:}1$ onto a line $\CP^1 \subset \CP^2$, forcing distinct momenta to share states and decoupling one combination; and $|C|=3$ is the threshold for an injective embedding $\Phi(\BZ) \hookrightarrow \CP^2$ as a smooth plane cubic at active rank $r=3$ (extending for complete $r=d\ge 3$ bands to an elliptic normal curve in $\CP^{d-1}$~\cite{Hashimoto2026,Hulek1986}).

\begin{figure*}[t]
  \centering
  \includegraphics[width=\textwidth]{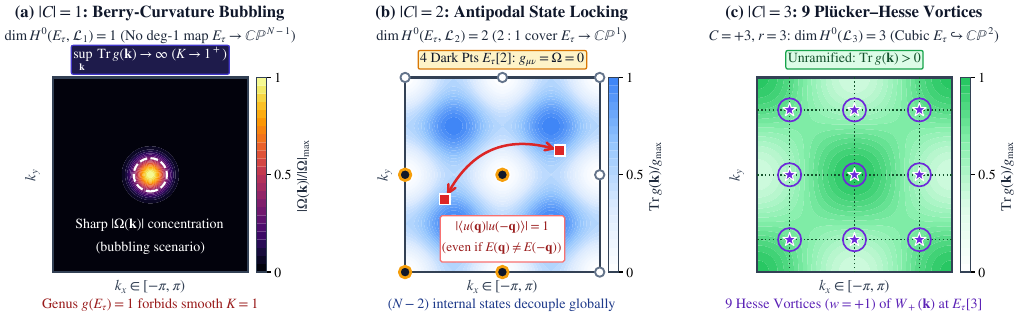}
  \caption{Low-$|C|$ trichotomy of \emph{algebro-geometric rigidity} in single-site 2D Bloch wavefunctions ($K \to |C|$) on the genus-$1$ Brillouin-zone elliptic curve $E_\tau$. (a) At $|C|=1$, $\dim H^0(E_\tau,\mathcal{L}_1)=1$ excludes any degree-$1$ holomorphic (or $N=2$ harmonic) map $E_\tau \to \CP^{N-1}$; as $K \to 1^+$, $\sup_{\mathbf{k}}\Tr g(\mathbf{k}) \to \infty$, accompanied in numerical minimizations by sharp Berry-curvature concentration. (b) At $|C|=2$, $\dim H^0(E_\tau,\mathcal{L}_2)=2$ confines $\Phi(E_\tau)$ to $\CP^1 \subset \CP^{N-1}$ (decoupling $N-2$ states), enforces antipodal state locking $|\langle u(\mathbf{q})|u(-\mathbf{q})\rangle|=1$ via the Weierstrass involution even when $E(\mathbf{q}) \neq E(-\mathbf{q})$, and produces $4$ optical dark momenta ($g_{\mu\nu}=\Omega=0$) at $E_\tau[2]$. (c) At $C=+3, r=3$, $\Phi: E_\tau \hookrightarrow \CP^2$ is unramified ($\Tr g > 0$ throughout $\BZ$) and exhibits $3^2=9$ Pl\"ucker--Hesse vortices ($w=+1$) of the chiral Wronskian $W_+(\mathbf{k})$ at $E_\tau[3]$ (extending for complete $r=d$ bands to $d^2$ torsion zeros at $E_\tau[d]$).}
  \label{fig:fig1}
\end{figure*}

In this Letter, we show that this projective geometry imposes \emph{algebro-geometric rigidity} on minimal-spread Bloch wavefunctions, yielding Riemann--Roch constraints for general $d = |C|$ and a low-$|C|$ trichotomy at $d = 1, 2, 3$ (Fig.~\ref{fig:fig1}). Without symmetry constraints, isolated rank-$1$ Bloch bundles over $T^2$ are classified topologically by $C \in H^2(T^2, \mathbb{Z}) \simeq \mathbb{Z}$, and on a genus-$0$ sphere $\CP^1$ smooth holomorphic maps $\CP^1 \to \CP^{N-1}$ exist for every degree $d \ge 1$. A 2D $\BZ$, however, has genus $g=1$: with complex modulus $\tau = (h_{xy} + i\sqrt{\det h})/h_{xx} \in \mathbb{H}$, it forms an elliptic curve $E_\tau = \mathbb{C}/(\mathbb{Z} + \tau\mathbb{Z})$ in $z = (k_x + \tau k_y)/(2\pi)$. For $K = d + \epsilon$ ($0 < \epsilon \ll 1$, relevant since finite-range, finite-band models cannot attain $K = |C|$ for $C \neq 0$, though approaching it closely~\cite{Zhao2026}), states exhibit metric blow-up when the algebraic locus is empty, or Morse--Bott stability and vortex persistence when nonempty, as illustrated in short-range tight-binding models. Here algebro-geometric rigidity means that eigenstate textures, optical matrix elements, and subband splittings in minimal-spread regimes are constrained by invariants of $(\Phi, E_\tau)$ (genus $g=1$, Riemann--Roch dimension $h^0(\mathcal{L}_d)$, Picard class $[\mathcal{L}_d] \in \Pic^d(E_\tau)$, Wronskian divisor, and Atiyah--Mumford stability~\cite{Atiyah1957,GriffithsHarris}) not determined by $C$ alone.

\emph{Algebro-geometric framework and active orbital rank.}---In complex coordinates $(z, \bar{z})$ on $E_\tau$ [with flat area element $d^2z \equiv \frac{i}{2}\,dz\wedge d\bar{z} = \frac{\mathrm{Im}\,\tau}{4\pi^2}\,d^2k$], the trace defect for $C = +d > 0$ is
\begin{equation}
  K - |C| = \frac{2}{\pi}\int_{E_\tau} \|(1 - P)\partial_{\bar{z}}|u\rangle\|^2\, d^2z
  \label{eq:trace_defect}
\end{equation}
(exchanging $\partial_{\bar{z}} \leftrightarrow \partial_z$ for $C = -d < 0$). For $C = +d > 0$, $K = d$ holds if and only if $(1-P)\partial_{\bar{z}}|u\rangle = 0$ throughout $\BZ$, so by Chow's theorem $\Phi(z) = [s_1(z) : \dots : s_N(z)] \in \CP^{N-1}$ is a base-point-free algebraic morphism pulling back $\mathcal{O}_{\CP^{N-1}}(1)$ to $\mathcal{L}_d \in \Pic^d(E_\tau)$, with sections $s_\alpha \in H^0(E_\tau, \mathcal{L}_d)$ having no common zero~\cite{Claassen2015,Mera2021a,Mera2021b,Mera2024}. On an elliptic curve ($g=1$), the Riemann--Roch theorem gives
\begin{equation}
  h^0(\mathcal{L}_d) \equiv \dim_{\mathbb{C}} H^0(E_\tau, \mathcal{L}_d) = d - g + 1 = d \quad (d \ge 1).
  \label{eq:RR}
\end{equation}
Define the $\BZ$-averaged orbital density matrix $\bar{\rho} \equiv \int_{\BZ} P(\mathbf{k})\,\frac{d^2k}{(2\pi)^2}$. Its range $V \equiv \mathrm{im}\,\bar{\rho} \simeq \mathbb{C}^r$ is the active orbital subspace of rank $r \equiv \mathrm{rank}\,\bar{\rho} = \dim_{\mathbb{C}}\mathrm{span}\{s_1,\dots,s_N\}$. Since $r=1$ gives a constant state ($C=0$) while $\mathcal{L}_d$ ($d\ge 2$) admits base-point-free linear subsystems of every dimension from $2$ to $d$, single-site ideal bands satisfy a sharp orbital-rank relation~\cite{SuppMat}: $d=1$ admits no solution, whereas each $d \ge 2$ realizes every integer rank $2 \le r \le \min(N, d)$ (complete at $r=d$, incomplete at $r<d$), leaving $N-r$ orthogonal internal states unoccupied throughout $\BZ$. When $N > d$ and the quantum metric is uniformly bounded, the smallest $N-d$ eigenvalues of $\bar{\rho}$ tend to zero as $K \to d$.

\emph{Regime I ($|C|=1$): Metric blow-up and curvature concentration.}---For $d = |C| = 1$, Eq.~\eqref{eq:RR} gives $h^0(\mathcal{L}_1) = 1$, so every global holomorphic section is proportional to a single Jacobi theta function $\vartheta_1(z - z_0|\tau)$ vanishing at $z_0$. Thus $\mathcal{M}_{\mathrm{hol},1} = \emptyset$: no single-site $|C|=1$ band can achieve $K=1$ for any finite $N$, and for $N=2$ ($\CP^1 \simeq S^2$) the Eells--Wood theorem~\cite{EellsWood1976} excludes any smooth harmonic map $(T^2, h) \to S^2$ of degree $\pm 1$.

\begin{figure*}[t]
  \centering
  \includegraphics[width=\textwidth]{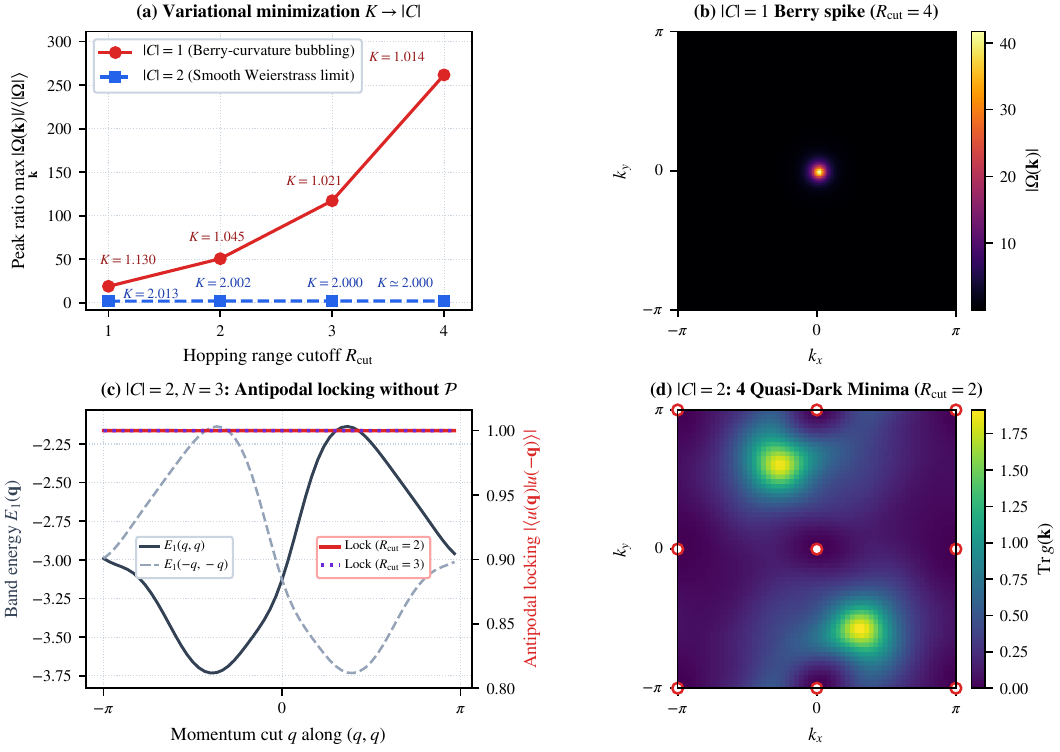}
  \caption{Tight-binding illustration of $|C|=1$ curvature concentration versus $|C|=2$ antipodal state locking and quasi-dark minima ($\tau = i$). (a) L-BFGS minimization of $K$ in $N=2$ models $H(\mathbf{k}) = \mathbf{d}(\mathbf{k})\cdot\bm{\sigma}$ with hopping range $|\mathbf{R}|_\infty \le R_{\mathrm{cut}}$. For $|C|=1$ (red circles), $\max_{\mathbf{k}}|\Omega|/\langle|\Omega|\rangle$ increases from $19.0$ to $261.8$ as $K \to 1.014$, whereas $|C|=2$ (blue squares) approaches $K \simeq 2.000$ with bounded ratio $2.19$. (b) Concentrated Berry curvature $|\Omega(\mathbf{k})|$ for $|C|=1$ ($R_{\mathrm{cut}}=4$). (c) Inversion-broken $N=3$, $|C|=2$ model ($R_{\mathrm{cut}}=2, 3$): despite $95.1\%$ dispersion asymmetry $E_1(\mathbf{q}) \neq E_1(-\mathbf{q})$ (solid vs dashed gray), the antipodal overlap $|\langle u(\mathbf{q})|u(-\mathbf{q})\rangle|$ averages $0.99998$. (d) Sampled quantum metric $\Tr g(\mathbf{k})$ ($R_{\mathrm{cut}}=2$), showing four quasi-dark grid minima ($\Tr g \le 2.81\times 10^{-4}$, red-white circles) near $E_\tau[2]$.}
  \label{fig:fig2}
\end{figure*}

Under any uniform metric bound $\sup_{\mathbf{k}}\Tr_h g(\mathbf{k}) \le M < \infty$, compactness yields a positive lower bound $K \ge 1 + \Delta(\tau, M) > 1$~\cite{SuppMat}. As $K \to 1^+$, the peak quantum metric must diverge, $\sup_{\mathbf{k}}\Tr_h g(\mathbf{k}) \to \infty$, and numerical minimizations display sharp Berry-curvature concentration [Fig.~\ref{fig:fig1}(a) and Figs.~\ref{fig:fig2}(a,b)], consistent with a Sacks--Uhlenbeck bubbling scenario~\cite{SacksUhlenbeck1981}. When orbitals instead sit at fractional Wyckoff positions $\mathbf{r}_\alpha$, Bloch periodicity twists each component by an Appell--Humbert flat line bundle $\mathcal{P}_{\mathbf{r}_\alpha} \in \Pic^0(E_\tau)$; Abel's theorem shifts the zero of $s_\alpha \in H^0(E_\tau, \mathcal{L}_1 \otimes \mathcal{P}_{\mathbf{r}_\alpha})$ by $\mathbf{r}_\alpha$, removing common zeros if and only if at least two nonzero orbital sections occupy distinct Wyckoff positions modulo the Bravais lattice~\cite{Ledwith2022,Zhao2026,SuppMat}.

\emph{Regime II ($|C|=2$): Orbital collapse, antipodal state locking, and dark momenta.}---At $d = |C| = 2$ ($N \ge 2$), the bound $2 \le r \le \min(N,2)$ gives $r = 2$, and $\mathcal{M}_{\mathrm{hol},2}$ is a smooth complex manifold of dimension $2N$~\cite{SuppMat}. At $K = 2$, the following three properties hold [Fig.~\ref{fig:fig1}(b)].

(i) \emph{Orbital collapse.} Since $r = \mathrm{rank}\,\bar{\rho} = 2$, $\Phi(E_\tau)$ lies in a projective line $\CP^1 \subset \CP^{N-1}$, leaving $N - 2$ orthogonal internal states decoupled throughout $\BZ$.

(ii) \emph{Antipodal state locking.} Every degree-$2$ morphism $E_\tau \to \CP^1$ is a Weierstrass $\wp$-function double cover invariant under the involution $\iota: z \mapsto 2z_0 - z$ ($\mathcal{L}_2 \simeq \mathcal{O}(2z_0)$), so $\Phi(z_0 + \delta z) = \Phi(z_0 - \delta z)$. Even when the Hamiltonian breaks spatial inversion symmetry $\mathcal{P}$ so that $E_1(\mathbf{k}_0+\mathbf{q}) \neq E_1(\mathbf{k}_0-\mathbf{q})$, antipodal momenta share the same projective eigenstate:
\begin{equation}
  \bigl|\langle u(\mathbf{k}_0 + \mathbf{q}) \mid u(\mathbf{k}_0 - \mathbf{q}) \rangle\bigr| = 1 \qquad (\forall \mathbf{q} \in \BZ).
  \label{eq:locking}
\end{equation}
For near-ideal bands $K = 2 + \epsilon$ ($\epsilon \ll 1$) satisfying $\sup_{\mathbf{k}}\Tr_h g(\mathbf{k}) \le M$ [$M > M_0(\tau)$, automatic for fixed range $R_{\mathrm{cut}}$, $\|H\|_{C^1} \le A$, and gap $\Delta_{\min} > 0$], Morse--Bott transverse coercivity around $\mathcal{M}_{\mathrm{hol},2}$ bounds the $\BZ$-averaged locking defect around $\mathbf{k}_0$ by $1 - \langle|\langle u(\mathbf{k}_0+\mathbf{q})|u(\mathbf{k}_0-\mathbf{q})\rangle|^2\rangle_{\BZ} \le C'(N,\tau,M)\epsilon$ and inactive $(N-2)$-state occupation by $O(\epsilon)$~\cite{SuppMat}.

(iii) \emph{Four dark momenta.} For a generic smooth band, $g_{\mu\nu}(\mathbf{k}_*) = 0$ imposes $4(N-1) \ge 4$ real conditions on $(k_x, k_y)$. At $K = 2$, $\partial_{\bar{z}}\Phi = 0$ reduces $g_{\mu\nu}(\mathbf{k}_*) = 0$ to the single complex equation $\partial_z\Phi(z_*) = 0$. By the Riemann--Hurwitz formula ($\deg R = 2d = 4$), $g_{\mu\nu}(\mathbf{k}_*) = \Omega(\mathbf{k}_*) = 0$ vanish simultaneously as nondegenerate quadratic minima at the four half-period points $\mathbf{k}_* \in \mathbf{k}_0 + E_\tau[2]$, causing interband electric-dipole matrix elements out of the band to vanish there; under small $C^3$ projector perturbations these zeros persist as four unique quasi-dark local minima~\cite{SuppMat}.

\emph{Regime III and higher $|C|$ ($d \ge 3$): Wronskian vortices and bundle stability.}---For $d = |C| \ge 3$ with $N \ge d$, a complete ideal band ($r = d$, called \emph{linearly full} when $N = d$) pulls back a very ample line bundle $\mathcal{L}_d$ ($\deg\mathcal{L}_d = d \ge 2g+1$) and embeds $\Phi: E_\tau \hookrightarrow \CP^{d-1}$ as a smooth elliptic normal curve, namely a plane cubic in $\CP^2$ at $d=3$ [Fig.~\ref{fig:fig1}(c)] and an elliptic quartic in $\CP^3$ at $d=4$~\cite{Hashimoto2026,Hulek1986}. Because $\Phi$ is an injective immersion ($\partial_z\Phi \neq 0$ everywhere), distinct momenta take distinct internal states and $\Tr g(\mathbf{k}) > 0$ throughout $\BZ$ (whereas $C=K=3$ at $r=2$ gives a $3{:}1$ cover onto $\CP^1$ of total ramification weight $6$), making $d = r = 3$ the minimal single-site embedding.

Higher derivatives of the Bloch states, which enter nonlinear optical responses~\cite{Ahn2022}, exhibit Wronskian zeros with quantized winding. For any smooth band taking values in a fixed $r$-dimensional active space $V \simeq \mathbb{C}^r$ ($r \ge 2$, including $K > d$), define in an orthonormal basis of $V$ the rank-$r$ \emph{chiral Wronskian} with $D = \partial_z = 2\pi(\bar{\tau}\partial_{k_x} - \partial_{k_y})/(\bar{\tau}-\tau)$ for $C > 0$ (or $D = \partial_{\bar{z}}$ for $C < 0$):
\begin{equation}
  W_r(\mathbf{k}) \equiv \det\bigl(|u(\mathbf{k})\rangle, \, D|u(\mathbf{k})\rangle, \, \dots, \, D^{r-1}|u(\mathbf{k})\rangle\bigr)
  \label{eq:wronskian}
\end{equation}
(denoted $W_+ \equiv W_3$ for $r=3, C>0$). Under a $U(1)$ gauge transformation $|u\rangle \mapsto e^{i\theta}|u\rangle$, triangular column operations cancel all derivatives of $\theta$, giving $W_r(\mathbf{k}) \mapsto e^{ir\theta(\mathbf{k})} W_r(\mathbf{k})$~\cite{SuppMat}. Thus $W_r$ defines a global section of $(\mathcal{E}_{\mathrm{Bloch}}^\vee)^{\otimes r}$ of Chern--Weil degree $rC$. Whenever its zeros are isolated, their winding numbers satisfy $\sum_j w_j = rC$ and mark linear dependence of $\{|u\rangle,\dots,D^{r-1}|u\rangle\}$ ($D^{r-1}|u\rangle \in \mathrm{span}\{|u\rangle,\dots,D^{r-2}|u\rangle\}$ where the first $r-1$ jets are independent; multiphoton susceptibility nodes also depend on band energies and velocities~\cite{SuppMat}). At $K = d$ ($|u\rangle = s/\|s\|$), triviality of $K_{E_\tau}$ makes $\widetilde{W}_r = \|s\|^r W_r$ a nonzero holomorphic section of $\mathcal{L}_d^{\otimes r}$ ($n_- = 0$ for $C>0$) of total zero multiplicity $rd$~\cite{Liu2025,Hashimoto2026,Hulek1986,Cotterill2020}. When the system is complete ($r = d$), Riemann--Roch jet filtration shows that $\operatorname{ord}_p W_d = 1$ precisely where $\mathcal{L}_d \simeq \mathcal{O}(dp)$. By Abel's theorem ($dp \equiv S_0$), $W_d$ has $d^2$ simple zeros ($w_j = \mathrm{sgn}\,C$) forming the $d$-torsion coset $\mathbf{k}_0 + E_\tau[d]$; for $d = 2, 3, 4$, this gives the $4$ dark points, $9$ plane-cubic Pl\"ucker--Hesse flexes, and $16$ quartic inflection zeros, respectively. These $d^2$ simple vortices persist under small $C^r$ projector perturbations within $V$ (or via projection $\Pi_V$ onto $V$ if extra orbitals mix in)~\cite{SuppMat}.

The complementary $(r-1)$-band subspace in $V$ is also constrained for $r \ge 3$. For any ideal band linearly full in $V \simeq \mathbb{C}^r$ ($r \ge 3$, complete or incomplete), $Q = I_r - P$ ($C[Q] = -C$, $K[Q] = d$) has rank-$1$ projected curvature off isolated branch points and admits no nontrivial orthogonal parallel splitting. Grassmannian block-metric nonadditivity~\cite{MeraMitscherling2022} and compactness show, without a pointwise upper bound on subband metrics, that any nontrivial smooth orthogonal splitting $Q' = A + B$ in $V$ ($C[Q'] = -C$, $\|Q' - Q\|_{L^2} < \delta$) incurs a positive weight cost $K[A] + K[B] \ge d + \Delta(P) > d$, while inactive $N-r$ orbitals split off at zero cost~\cite{SuppMat}. For complete systems ($r = d \ge 3$), $0 \to \mathcal{L}_d^\vee \to \mathcal{O}_{E_\tau}^{\oplus d} \to \mathcal{Q} \to 0$ identifies $\mathrm{im}\,Q$ holomorphically with the unique Mumford-stable Atiyah bundle of coprime rank $d-1$, degree $d$, slope $\mu = d/(d-1)$ ($3/2$ at $d=3$), and determinant $\mathcal{L}_d$, excluding ideal subband splittings~\cite{Atiyah1957,SuppMat}.

\begin{figure}[t]
  \centering
  \includegraphics[width=\columnwidth]{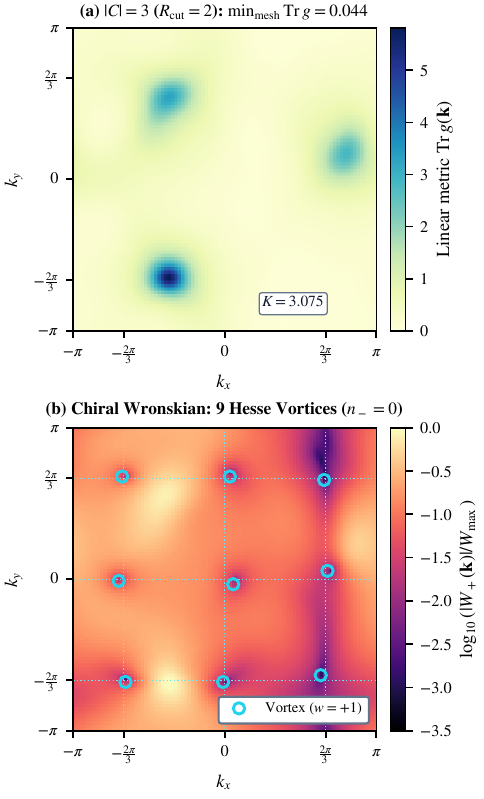}
  \caption{Short-range ($R_{\mathrm{cut}}=2$) $3$-band tight-binding approximation to an ideal $C=+3$ band ($\tau = i$). (a) Quantum metric trace $\Tr g(\mathbf{k})$, positive at all sampled momenta ($\min_{\mathrm{mesh}} \Tr g = 0.044$, $K = 3.075$). (b) Chiral Wronskian $\log_{10}(|W_+(\mathbf{k})|/W_{\max})$ and gauge-invariant plaquette winding on the $90\times 90$ mesh, showing $(n_+, n_-) = (9, 0)$ Pl\"ucker--Hesse vortices ($w = +1$, cyan circles) near $E_\tau[3]$.}
  \label{fig:fig3}
\end{figure}

\emph{Numerical verification.}---Tight-binding simulations illustrate the $d=1,2,3$ regimes and the $d=4$ torsion pattern. In $N=2$ models $H(\mathbf{k}) = \mathbf{d}(\mathbf{k})\cdot\bm{\sigma}$ ($|\mathbf{R}|_\infty \le R_{\mathrm{cut}} \in \{1..4\}$, $\tau=i$) under L-BFGS minimization of $K$ with a Berg--L\"uscher sector constraint~\cite{SuppMat}, lowering $K = 1.130 \to 1.014$ for $|C|=1$ increases $\max_{\mathbf{k}}|\Omega|/\langle|\Omega|\rangle$ from $19.0$ to $261.8$ [Figs.~\ref{fig:fig2}(a,b)], whereas $|C|=2$ approaches $K \simeq 2.000$ with peak ratio $2.19$. Truncating an $SU(3)$-rotated $|C|=2, N=3$ theta-projector model with asymmetric dispersion to $R_{\mathrm{cut}}=2$ ($K = 2.031$) gives $\max_{\mathbf{k}}|E_1(\mathbf{k})-E_1(-\mathbf{k})|/\Delta E_1 = 95.1\%$ dispersion asymmetry ($\Delta E_1 \equiv \max E_1 - \min E_1$) while maintaining $0.99998$ mean antipodal overlap ($\min_{\mathbf{q}} 0.99990$) [Fig.~\ref{fig:fig2}(c)], third $\bar{\rho}$ eigenvalue $5.0\times 10^{-6}$ ($4.9\times 10^{-7}$ at $R_{\mathrm{cut}}=3$), and four quasi-dark grid minima ($\Tr g \le 2.81\times 10^{-4}$) near $E_\tau[2]$ [Fig.~\ref{fig:fig2}(d)].

For $N=3, C=+3$, truncating a plane-cubic Hamiltonian to $R_{\mathrm{cut}}=2$ ($K = 3.075$) yields $\min_{\mathrm{mesh}}\Tr g = 0.044$ [Fig.~\ref{fig:fig3}(a)], $(n_+, n_-) = (9, 0)$ plaquette vortices near $E_\tau[3]$ [Fig.~\ref{fig:fig3}(b)], and variational finite-range splitting excesses $K_a+K_b-3 \approx 1.68$ for $(0,-3)$ and $3.06$ for $(-1,-2)$. An oblique $\tau = 0.28 + 0.92i$, Picard-shifted $R_{\mathrm{cut}}=2$ model (whose $(g_{\mu\nu},\Omega)$ exhibits an $\approx 84.4\%$ minimum max-norm relative discrepancy across the $15$ nontrivial constant-basis operations in $D_4 \times \{1,\mathcal{T}\}$) yields the mean local estimate $\langle\tau_{\mathrm{est}}(\mathbf{k})\rangle = 0.28 + 0.94i$ and retains $(9, 0)$ shifted vortices. Likewise, an $N=4, C=+4$ elliptic-quartic model at $R_{\mathrm{cut}}=2$ ($K = 4.093$, $\min_{\mathrm{mesh}}\Tr g = 0.129$) and $R_{\mathrm{cut}}=4$ ($K = 4.008$) exhibits $(n_+, n_-) = (16, 0)$ plaquette vortices of $W_4(\mathbf{k})$ near $\mathbf{k}_0 + E_\tau[4]$~\cite{SuppMat}.

\emph{Experimental outlook.}---Existing moir\'e FCI platforms operate in multi-sublattice $|C|=1$ regimes, whereas synthetic single-site lattices have been studied away from $K \to |C|$. In single-pillar 2D photonic-crystal slabs supporting three or more multipole modes, multichannel polarimetric and interferometric measurements resolving relative mode amplitudes and phases~\cite{Gianfrate2020,Yin2020} could reconstruct $P(\mathbf{k})$ to test $|C|=2$ antipodal locking, quasi-dark minima near $E_\tau[2]$, $|W_r(\mathbf{k})|$ zeros, and signed plaquette windings $w_\square$~\cite{SuppMat}. Multi-level ultracold atoms in 2D Raman optical lattices~\cite{Wu2016,Yi2023} similarly provide a route to probe $|\langle u(\mathbf{q})|u(-\mathbf{q})\rangle|$ and the winding of $W_r(\mathbf{k})$ via momentum-resolved Stern--Gerlach tomography and Bloch-oscillation interferometry. These results identify experimentally accessible signatures of the algebro-geometric structure of Bloch wavefunctions.

\begin{acknowledgments}
\emph{Acknowledgments.}---The author thanks Google for providing a complimentary upgrade to Google Antigravity.
\end{acknowledgments}

\emph{AI use disclosure.}---The algebro-geometric approach to band theory and the research direction of this work were conceived by the author. The numerical code, figures, manuscript text, and mathematical proofs were developed iteratively by the author using Google Antigravity (Gemini 4 Carbon) and ChatGPT (GPT-6.2), with the author directing the formulation, revising intermediate drafts and derivations, and checking the resulting proofs, numerical calculations, and references.

\emph{Data availability.}---The analytical derivations and numerical benchmark data are included in the article and Supplemental Material, and the Python simulation and figure-generation codes that support the findings of this article are openly available on Zenodo and GitHub~\cite{DataRepo}.

\clearpage
\onecolumngrid
\begin{center}
\textbf{\large Supplemental Material for ``Beyond Chern Numbers: Algebro-Geometric Rigidity of Bloch Wavefunctions''}\\[0.6em]
Yusuke Imai$^{1*}$\\[6pt]
{\small $^{1}$Department of Electrical and Computer Engineering, Aarhus University;}\\
{\small Finlandsgade 22, 8200 Aarhus N, Denmark.}\\
{\small $^{*}$Corresponding author. Email: \texttt{93imaiyusuke@gmail.com}}
\end{center}
\vspace{0.8em}

\setcounter{equation}{0}
\setcounter{figure}{0}
\setcounter{table}{0}
\setcounter{section}{0}
\renewcommand{\theequation}{S\arabic{equation}}
\renewcommand{\thefigure}{S\arabic{figure}}
\renewcommand{\thetable}{S\arabic{table}}
\renewcommand{\theHequation}{S\arabic{equation}}
\renewcommand{\theHfigure}{S\arabic{figure}}
\renewcommand{\theHtable}{S\arabic{table}}
\renewcommand{\theHsection}{S\arabic{section}}

\section*{Overview and Physics--Mathematics Dictionary}

To make this Supplemental Material accessible to both condensed-matter and mathematical-physics readers, each section S1--S6 is divided into two parts:
\begin{itemize}
  \item \textbf{Part A (Physical Derivation and Intuition):} Derives the results in standard Bloch-band language using cell-periodic spinors $|u(\mathbf{k})\rangle$, band projectors $P(\mathbf{k}) = |u(\mathbf{k})\rangle\langle u(\mathbf{k})|$, Jacobi theta and Weierstrass elliptic wavefunctions, matrix algebra, and tight-binding Hamiltonians. Readers interested primarily in the physical mechanisms can follow Parts~A independently.
  \item \textbf{Part B (Mathematical Formulation and Proof):} Presents mathematical proofs, stating the hypotheses, function spaces, compactness arguments, and perturbative error bounds.
\end{itemize}
Table~\ref{tab:dictionary} summarizes the dictionary between Bloch-band concepts and the algebro-geometric objects used in Secs.~S1--S6.

\begin{table}[h]
\centering
\caption{Dictionary between condensed-matter Bloch-band theory and algebraic geometry on the Brillouin-zone torus.}
\label{tab:dictionary}
{\footnotesize
\begin{ruledtabular}
\begin{tabular}{p{0.32\textwidth}p{0.61\textwidth}}
\textbf{Algebro-geometric / analytic term} & \textbf{Physical meaning in Bloch-band theory} \\
\hline
Projective map $\Phi: \BZ \to \CP^{N-1}$ and Bloch-state image $\Phi(\BZ)$ &
At each $\mathbf{k}$, an $N$-component Bloch state $|u(\mathbf{k})\rangle = (u_1,\dots,u_N)^T$ is defined up to a $U(1)$ gauge phase, so $P(\mathbf{k}) = |u(\mathbf{k})\rangle\langle u(\mathbf{k})|$ specifies a point $\Phi(\mathbf{k}) = [u_1(\mathbf{k}):\dots:u_N(\mathbf{k})] \in \CP^{N-1}$. The image of $\Phi$ across $\BZ$ is the Bloch-state image $\Phi(\BZ) \subset \CP^{N-1}$. \\[0.35em]
Elliptic curve $E_\tau = \mathbb{C}/(\mathbb{Z}+\tau\mathbb{Z})$ (genus $g = 1$) &
The 2D Brillouin-zone torus $[-\pi,\pi)^2$ with complex coordinate $z = (k_x + \tau k_y)/(2\pi)$ ($\mathrm{Im}\,\tau > 0$), where $\tau = (h_{xy}+i\sqrt{\det h})/h_{xx}$ encodes the anisotropy and skewness of the unimodular reference metric $h_{\mu\nu}$. \\[0.35em]
Holomorphic line bundle $\mathcal{L}_d \in \Pic^d(E_\tau)$ and global sections $s_\alpha \in H^0(E_\tau, \mathcal{L}_d)$ &
For an ideal band ($K = C = +d > 0$), $(1-P)\partial_{\bar{z}}|u\rangle = 0$ allows $|u(\mathbf{k})\rangle = s(z)/\|s(z)\|$ to be represented by $N$ holomorphic functions $s_1(z),\dots,s_N(z)$ sharing a quasi-periodic phase multiplier of Chern degree $d$ across $\BZ$. \\[0.35em]
Base-point-free linear system ($\bigcap_{\alpha=1}^N \mathrm{Zero}(s_\alpha) = \emptyset$) &
Everywhere normalizable Bloch state: $\|s(z)\|^2 = \sum_{\alpha=1}^N |s_\alpha(z)|^2 > 0$ throughout $\BZ$. A common zero $s_1(z_0) = \dots = s_N(z_0) = 0$ produces a point singularity unless removed by a common factor. \\[0.35em]
Appell--Humbert flat bundle $\mathcal{P}_{\mathbf{r}_\alpha} \in \Pic^0(E_\tau)$ &
Intracell Bloch phase factor $u_\alpha(\mathbf{k}+\mathbf{G}) = e^{-i\mathbf{G}\cdot\mathbf{r}_\alpha} e^{i\theta_{\mathbf{G}}(\mathbf{k})} u_\alpha(\mathbf{k})$ acquired when orbital $\alpha$ occupies fractional Wyckoff position $\mathbf{r}_\alpha$ in the unit cell. \\[0.35em]
Riemann--Roch dimension $h^0(\mathcal{L}_d) = d - g + 1 = d$ and active orbital rank $2 \le r \le \min(N,d)$ &
$h^0(\mathcal{L}_d) = d$ is the dimension of the space of holomorphic quasi-periodic sections for an ideal Chern-$d$ band; $r = \mathrm{rank}\,\bar{\rho} = \dim_{\mathbb{C}}\mathrm{span}\{s_1,\dots,s_N\}$ is the dimension of the active orbital subspace spanned across $\BZ$ (complete at $r=d$, incomplete at $r<d$). \\[0.35em]
Complete elliptic normal curve ($r = d \ge 3$) and rank-$r$ chiral Wronskian $W_r(\mathbf{k})$ &
When $r = d \ge 3$, $\Phi(\BZ) \hookrightarrow \CP^{d-1}$ is an unramified degree-$d$ curve ($d=3$: plane cubic in $\CP^2$; $d=4$: quartic in $\CP^3$) with $\Tr g > 0$ throughout $\BZ$ and $d^2$ simple inflection zeros of $W_r = \det(u, Du, \dots, D^{r-1}u)$ on $\mathbf{k}_0 + E_\tau[d]$. \\[0.35em]
Sacks--Uhlenbeck bubbling vs.\ bounded-metric class $\mathcal{F}_d(M)$ &
Bubbling refers to concentration of quantized Berry flux $2\pi$ into vanishing momentum area ($\sup_{\mathbf{k}}\Tr_h g \to \infty$). Requiring $\sup_{\mathbf{k}}\Tr_h g(\mathbf{k}) \le M < \infty$ (satisfied for finite-range, bounded-amplitude Hamiltonians with a finite energy gap) excludes bubbling. \\[0.35em]
Morse--Bott transverse coercivity on $\mathcal{N}_{P_0}^{H^1}$ &
Quadratic lower bound on $K - 2 \propto \|\bar{\partial}_J P\|_{L^2}^2$ for deformations orthogonal to the manifold $\mathcal{M}_{\mathrm{hol},2}$ of ideal $C=2$ bands, implying $\|P_\epsilon - P_0\|_{H^1} = O(\sqrt{\epsilon})$. \\[0.35em]
Mumford-stable Atiyah bundle $\mathcal{Q}$ ($r = d \ge 3$) and irreducible connection $\nabla^Q$ ($r \ge 3$) &
For complete bands ($r = d \ge 3$), the quotient $\mathcal{Q}$ ($\mu = \frac{d}{d-1}$) is Mumford-stable and holomorphically indecomposable; more generally, for any linearly full active space ($r \ge 3$, including $3 \le r < d$), the projected connection $\nabla^Q = Q\circ d$ on $Q = I_r - P$ is irreducible, so splitting $Q$ into orthogonal subbands $A + B$ in $V$ incurs $K[A] + K[B] - d > 0$ without assuming a pointwise subband-metric cap. \\
\end{tabular}
\end{ruledtabular}
}
\end{table}

\section{S1. Physical Position Operator, Wyckoff Phase Twists, and the $|C|=1$ Single-Site Obstruction}

\subsection*{A. Physical Derivation and Intuition}

\textbf{1. Intracell orbital positions and quantum geometry.}
Consider a 2D crystal with Bravais lattice $\Lambda = \mathbb{Z}\mathbf{a}_1 + \mathbb{Z}\mathbf{a}_2$, reciprocal basis $\mathbf{G}_1, \mathbf{G}_2$ ($\mathbf{a}_i\cdot\mathbf{G}_j = 2\pi\delta_{ij}$), and $N$ localized internal orbitals $|\mathbf{R},\alpha\rangle$ ($\alpha = 1,\dots,N$) at positions $\mathbf{R} + \mathbf{r}_\alpha$ ($\mathbf{r}_\alpha = x_\alpha\mathbf{a}_1 + y_\alpha\mathbf{a}_2$). Because the physical position operator $\hat{\mathbf{r}}$ measures spatial coordinates $\mathbf{R} + \mathbf{r}_\alpha$ (entering the dipole velocity operator $\hat{\mathbf{v}}(\mathbf{k}) = \hbar^{-1}\partial_{\mathbf{k}} H(\mathbf{k})$), the Bloch eigenstate includes the intracell phase factor $e^{i\mathbf{k}\cdot\mathbf{r}_\alpha}$:
\begin{equation}
  |\psi_{n\mathbf{k}}\rangle = \frac{1}{\sqrt{N_{\mathrm{cell}}}} \sum_{\mathbf{R}, \alpha} e^{i\mathbf{k}\cdot(\mathbf{R}+\mathbf{r}_\alpha)} u_{n\alpha}(\mathbf{k}) |\mathbf{R}, \alpha\rangle.
\end{equation}
In this convention, the quantum geometric tensor
\begin{equation}
  \mathcal{Q}_{\mu\nu}(\mathbf{k}) = \langle \partial_{k_\mu} u(\mathbf{k}) | [1 - P(\mathbf{k})] | \partial_{k_\nu} u(\mathbf{k})\rangle = g_{\mu\nu}(\mathbf{k}) + \frac{i}{2}\Omega_{\mu\nu}(\mathbf{k}), \qquad P(\mathbf{k}) = |u(\mathbf{k})\rangle\langle u(\mathbf{k})|,
\end{equation}
determines optical absorption sum rules and the gauge-invariant Marzari--Vanderbilt Wannier spread. Since $|\psi_{n,\mathbf{k}+\mathbf{G}}\rangle$ and $|\psi_{n\mathbf{k}}\rangle$ represent the same state up to a $U(1)$ phase $e^{i\theta_{\mathbf{G}}(\mathbf{k})}$, shifting $\mathbf{k} \mapsto \mathbf{k} + \mathbf{G}$ ($\mathbf{G} = m\mathbf{G}_1 + n\mathbf{G}_2$) gives the boundary condition
\begin{equation}
  u_\alpha(\mathbf{k} + \mathbf{G}) = e^{-i\mathbf{G}\cdot\mathbf{r}_\alpha} e^{i\theta_{\mathbf{G}}(\mathbf{k})} u_\alpha(\mathbf{k}).
  \label{eq:Wyckoff_BC}
\end{equation}
When all $N$ internal states occupy a single Wyckoff site per unit cell ($\mathbf{r}_1 \equiv \dots \equiv \mathbf{r}_N \equiv \mathbf{0} \pmod\Lambda$ after choosing that site as the origin), $e^{-i\mathbf{G}\cdot\mathbf{r}_\alpha} = 1$ for each $\alpha$. In this single-site setting, $P_{\alpha\beta}(\mathbf{k}) = u_\alpha(\mathbf{k}) u_\beta^*(\mathbf{k})$ satisfies $P(\mathbf{k}+\mathbf{G}) = P(\mathbf{k})$ and defines an untwisted map $\Phi: \BZ \to \CP^{N-1}$.

\textbf{2. Sign convention between Berry curvature and holomorphicity.}
Throughout the Main Text, this Supplemental Material, and the simulation code, we adopt the following conventions:
\begin{equation}
  A_\mu(\mathbf{k}) \equiv -i\langle u(\mathbf{k})|\partial_{k_\mu} u(\mathbf{k})\rangle, \qquad
  \Omega(\mathbf{k}) \equiv \partial_{k_x} A_y - \partial_{k_y} A_x = 2\,\mathrm{Im}\langle\partial_{k_x} u|(1-P)|\partial_{k_y} u\rangle = -i\Tr\bigl(P[\partial_{k_x}P,\partial_{k_y}P]\bigr),
  \label{eq:Berry_sign}
\end{equation}
with $C \equiv (2\pi)^{-1}\int_{\BZ}\Omega(\mathbf{k})\,d^2k \in \mathbb{Z}$. To determine which sign of $C$ corresponds to holomorphicity in $z = (k_x + \tau k_y)/(2\pi)$ ($\mathrm{Im}\,\tau > 0$, $\mathbf{k} = \frac{k_x}{2\pi}\mathbf{G}_1 + \frac{k_y}{2\pi}\mathbf{G}_2$), apply the chain rule $\partial_{k_x} = (2\pi)^{-1}(\partial_z + \partial_{\bar{z}})$ and $\partial_{k_y} = (2\pi)^{-1}(\tau\partial_z + \bar{\tau}\partial_{\bar{z}})$. With $|D_\mu u\rangle \equiv (1-P)|\partial_{k_\mu} u\rangle$, substitution into $g_{\mu\nu} = \mathrm{Re}\langle D_\mu u|D_\nu u\rangle$ and $\Omega = 2\,\mathrm{Im}\langle D_x u|D_y u\rangle$ gives
\begin{equation}
  \Tr_h g(\mathbf{k}) - \Omega(\mathbf{k}) = \frac{\mathrm{Im}\,\tau}{\pi^2}\,\|(1-P)\partial_{\bar{z}}|u\rangle\|^2, \qquad
  \Tr_h g(\mathbf{k}) + \Omega(\mathbf{k}) = \frac{\mathrm{Im}\,\tau}{\pi^2}\,\|(1-P)\partial_{z}|u\rangle\|^2,
  \label{eq:K_minus_C_pointwise}
\end{equation}
where $h^{\mu\nu}$ is the inverse of the unimodular metric $h_{\mu\nu} = (\mathrm{Im}\,\tau)^{-1}\begin{psmallmatrix} 1 & \mathrm{Re}\,\tau \\ \mathrm{Re}\,\tau & |\tau|^2 \end{psmallmatrix}$ ($\det h = 1$). Integrating the first relation over $[-\pi,\pi)^2$ with $d^2z \equiv \frac{i}{2}\,dz\wedge d\bar{z} = \frac{\mathrm{Im}\,\tau}{4\pi^2}\,d^2k$ yields Eq.~(2) of the Main Text for $C = +d > 0$:
\begin{equation}
  K - C = \frac{1}{2\pi}\int_{\BZ}\bigl[\Tr_h g(\mathbf{k}) - \Omega(\mathbf{k})\bigr]\,d^2k = \frac{2}{\pi}\int_{E_\tau}\|(1-P)\partial_{\bar{z}}|u\rangle\|^2\,d^2z \;\ge\; 0.
\end{equation}
Holomorphicity in $z$, $(1-P)\partial_{\bar{z}}|u\rangle = 0$, gives $\Omega(\mathbf{k}) = +\frac{\mathrm{Im}\,\tau}{2\pi^2}\|(1-P)\partial_z|u\rangle\|^2 \ge 0$ and corresponds to $C = +d > 0$, whereas anti-holomorphicity in $z$, $(1-P)\partial_z|u\rangle = 0$, gives $\Omega(\mathbf{k}) \le 0$ and $C = -d < 0$.

\textbf{3. Single-site $|C|=1$ obstruction and multi-Wyckoff evasion.}
Suppose a band with $C = +1$ satisfies $K = 1$, so $(1-P)\partial_{\bar{z}}|u\rangle = 0$ everywhere. Locally rescaling $|u(\mathbf{k})\rangle$ by a smooth nonzero complex factor writes $|u(\mathbf{k})\rangle = f(z)/\|f(z)\|$ with $N$ holomorphic functions $f_1(z), \dots, f_N(z)$ satisfying $\sum_{\alpha=1}^N |f_\alpha(z)|^2 > 0$ throughout $\mathbb{C}$.

Transporting $\mathbf{k}$ around $\BZ$ ($z \mapsto z+1$ and $z \mapsto z+\tau$) winds the phase of $f(z)$ once ($C=+1$). On a single-site lattice ($\mathbf{r}_\alpha = \mathbf{0}$), all components $f_1(z), \dots, f_N(z)$ satisfy the same quasi-periodic boundary condition, namely that of the Jacobi theta function $\vartheta_1(z - z_0 | \tau)$. For degree $d = 1$ on a torus, there is a one-dimensional space of holomorphic sections, and every nonzero section vanishes at $z = z_0$:
\begin{equation}
  f_\alpha(z) = c_\alpha\,\vartheta_1(z - z_0 \mid \tau) \qquad (\alpha = 1,\dots,N).
\end{equation}
At $z = z_0$, all $N$ components vanish simultaneously; factoring out $\vartheta_1(z-z_0|\tau)$ reduces $[f_1(z):\dots:f_N(z)] = [c_1:\dots:c_N]$ to a constant state with $C = 0$. Increasing $N$ does not remove the common zero as long as all orbitals occupy the same Wyckoff site.

By contrast, if two orbitals $\alpha$ and $\beta$ occupy distinct fractional Wyckoff positions $\mathbf{r}_\alpha \not\equiv \mathbf{r}_\beta \pmod\Lambda$ (such as the two sublattices of a honeycomb model), the boundary phase $e^{-i\mathbf{G}\cdot\mathbf{r}_\alpha}$ in Eq.~\eqref{eq:Wyckoff_BC} shifts the zero of $f_\alpha(z)$ to $z_\alpha = z_0 - (y_\alpha - \tau x_\alpha)$. Since $z_\alpha \neq z_\beta$, $|f_\alpha(z)|^2 + |f_\beta(z)|^2 > 0$ throughout $\BZ$, permitting a smooth ideal $|C|=1$ band.

\subsection*{B. Mathematical Formulation and Proof}

Under Eq.~\eqref{eq:Berry_sign}, the tautological Bloch subbundle $\mathcal{E}_{\mathrm{Bloch}} \subset E_\tau\times\mathbb{C}^N$ (with fiber $\mathbb{C}|u(\mathbf{k})\rangle$) has Berry connection $iA$, curvature $F_{\nabla} = i\,dA = i\Omega\,dk_x\wedge dk_y$, and Chern--Weil degree $\int_{\BZ} c_1(\mathcal{E}_{\mathrm{Bloch}}) = \frac{i}{2\pi}\int_{\BZ} F_{\nabla} = -C = -d$. Its dual pullback bundle $\mathcal{E}_{\mathrm{Bloch}}^\vee = \Phi^*\mathcal{O}_{\CP^{N-1}}(1) \simeq \mathcal{L}_d$ therefore has degree $\deg \mathcal{L}_d = \int_{\BZ} c_1(\mathcal{E}_{\mathrm{Bloch}}^\vee) = +C = +d > 0$.

At $K = C = +d$, lifting $[u(z)]$ to an entire nowhere-vanishing holomorphic tuple $f(z) = (f_1(z), \dots, f_N(z)): \mathbb{C} \to \mathbb{C}^N \setminus \{0\}$ under Eq.~\eqref{eq:Wyckoff_BC} gives
\begin{equation}
  f_\alpha(z + m + n\tau) = \chi_\alpha(m, n)\, \Lambda_{m,n}(z)\, f_\alpha(z), \qquad \chi_\alpha(m,n) = e^{-2\pi i (m x_\alpha + n y_\alpha)} \in U(1),
  \label{eq:automorphy}
\end{equation}
where $\Lambda_{m,n}(z) \in \mathcal{O}^\times(\mathbb{C})$ is a common automorphy factor of degree $d = |C|$ defining $\mathcal{L}_d \in \Pic^d(E_\tau)$. On the lattice generators, $\chi_\alpha(1,0) = e^{-2\pi i x_\alpha}$ and $\chi_\alpha(0,1) = e^{-2\pi i y_\alpha}$, so $\chi_\alpha = \chi_\beta$ if and only if $\mathbf{r}_\alpha \equiv \mathbf{r}_\beta \pmod\Lambda$. By the Appell--Humbert theorem, $\chi \mapsto \mathcal{P}_\chi$ is a group isomorphism from $\mathrm{Hom}(\mathbb{Z}+\tau\mathbb{Z}, U(1))$ to $\Pic^0(E_\tau) \simeq \widehat{E}_\tau$ (injective on $\mathbb{R}^2/\Lambda$), giving
\begin{equation}
  f_\alpha \in H^0\bigl(E_\tau, \mathcal{L}_d \otimes \mathcal{P}_{\mathbf{r}_\alpha}\bigr) \qquad (\alpha = 1, \dots, N), \qquad \bigcap_{\alpha=1}^N \mathrm{Zero}(f_\alpha) = \emptyset.
  \label{eq:general_sections}
\end{equation}

\textbf{Theorem S1 (Riemann--Roch and Wyckoff Obstruction for $|C|=1$).} \emph{For $d = |C| = 1$, $\dim_{\mathbb{C}} H^0(E_\tau, \mathcal{L}_1 \otimes \mathcal{P}_{\mathbf{r}_\alpha}) = 1$ for each $\alpha = 1,\dots,N$. Taking the reference automorphy factor $\Lambda_{1,0}(z) = -1$ and $\Lambda_{0,1}(z) = -e^{-\pi i\tau - 2\pi i(z - z_0)}$ of $f_0(z) = \vartheta_1(z - z_0|\tau)$, every global section of $\mathcal{L}_1 \otimes \mathcal{P}_{\mathbf{r}_\alpha}$ has the form}
\begin{equation}
  f_\alpha(z) = c_\alpha\, e^{-2\pi i x_\alpha z}\, \vartheta_1(z - z_\alpha \mid \tau), \qquad z_\alpha \equiv z_0 - (y_\alpha - \tau x_\alpha) \pmod{\mathbb{Z}+\tau\mathbb{Z}},
  \label{eq:explicit_falpha}
\end{equation}
\emph{with $c_\alpha \in \mathbb{C}$. The base-point-free condition $\bigcap_{\alpha=1}^N \mathrm{Zero}(f_\alpha) = \emptyset$ holds if and only if at least two components are nonzero ($c_\alpha \neq 0, c_\beta \neq 0$) and occupy distinct Wyckoff positions $\mathbf{r}_\alpha \not\equiv \mathbf{r}_\beta \pmod\Lambda$. In a single-site Bravais lattice ($\mathbf{r}_1 \equiv \dots \equiv \mathbf{r}_N \pmod\Lambda$), $\mathcal{M}_{\mathrm{hol},1} = \emptyset$ for all finite $N$, and for $N=2$ no smooth harmonic map $(T^2, h) \to \CP^1$ of degree $\pm 1$ exists.}

\emph{Proof.} Since $\deg(\mathcal{L}_1 \otimes \mathcal{P}_{\mathbf{r}_\alpha}) = 1 > 2g - 2 = 0$, Riemann--Roch on $E_\tau$ ($g=1$) gives $h^0(\mathcal{L}_1\otimes\mathcal{P}_{\mathbf{r}_\alpha}) = 1$. From $\vartheta_1(w+1|\tau) = -\vartheta_1(w|\tau)$ and $\vartheta_1(w+\tau|\tau) = -e^{-\pi i\tau - 2\pi i w}\vartheta_1(w|\tau)$, Eq.~\eqref{eq:explicit_falpha} satisfies
\begin{align}
  \frac{f_\alpha(z+1)}{f_\alpha(z)} &= e^{-2\pi i x_\alpha}(-1) = \chi_\alpha(1,0)\,\Lambda_{1,0}(z), \\
  \frac{f_\alpha(z+\tau)}{f_\alpha(z)} &= e^{-2\pi i x_\alpha\tau}\bigl(-e^{-\pi i\tau - 2\pi i[z - z_0 + (y_\alpha - \tau x_\alpha)]}\bigr) = e^{-2\pi i y_\alpha}\bigl(-e^{-\pi i\tau - 2\pi i(z-z_0)}\bigr) = \chi_\alpha(0,1)\,\Lambda_{0,1}(z),
\end{align}
with unique simple zero on $E_\tau$ at $z \equiv z_\alpha \pmod{\mathbb{Z}+\tau\mathbb{Z}}$. Since $\{1, \tau\}$ is an $\mathbb{R}$-basis of $\mathbb{C}$, $z_\alpha \equiv z_\beta \pmod{\mathbb{Z}+\tau\mathbb{Z}}$ holds if and only if $\mathbf{r}_\alpha \equiv \mathbf{r}_\beta \pmod\Lambda$. Thus $\bigcap_{\alpha=1}^N \mathrm{Zero}(f_\alpha) = \emptyset$ holds if and only if there exist $\alpha, \beta$ with $c_\alpha \neq 0$, $c_\beta \neq 0$, and $\mathbf{r}_\alpha \not\equiv \mathbf{r}_\beta \pmod\Lambda$. On a single Wyckoff site, all $f_\alpha$ vanish at $z_0$ (for $C=-1$, apply the same argument in $\bar{z}$); for $N=2$ ($\CP^1 \simeq S^2$), Eells and Wood [Topology \textbf{15}, 263 (1976)] proved that no smooth harmonic map $(T^2, h) \to S^2$ of degree $\pm 1$ exists for any flat metric $h$. $\square$

\section{S2. Non-Bubbling Compactness, $|C|=2$ Properties, and Perturbative Stability at $K = 2 + \epsilon$}

\subsection*{A. Physical Derivation and Intuition}

\textbf{1. Bounded quantum metric and the $|C|=1$ versus $|C|=2$ limits.}
In two momentum dimensions, $K[P] = \frac{1}{2\pi}\int_{\BZ}\Tr_h g(\mathbf{k})\,d^2k$ is scale-invariant: rescaling a localized texture of width $\xi$ by $\mathbf{k} \mapsto \mathbf{k}/\lambda$ multiplies derivatives by $\lambda$ and shrinks the area element by $\lambda^{-2}$. A sequence of smooth bands can therefore lower $K$ toward $|C|$ by concentrating Berry curvature into a narrow region of width $\xi \to 0$ (Sacks--Uhlenbeck bubbling) while becoming nearly constant elsewhere in $\BZ$.

In a gapped tight-binding model with finite hopping cutoff $R_{\mathrm{cut}}$, bounded hopping norm $\|H\|_{C^1} \le A$, and energy gap $\Delta_{\min} > 0$, perturbation theory for the projected derivative $(1-P)\partial_{k_\mu}|u_1(\mathbf{k})\rangle$,
\begin{equation}
  (1-P(\mathbf{k}))\partial_{k_\mu}|u_1(\mathbf{k})\rangle = \sum_{m \ge 2} \frac{\langle u_m(\mathbf{k})|\partial_{k_\mu} H(\mathbf{k})|u_1(\mathbf{k})\rangle}{E_1(\mathbf{k}) - E_m(\mathbf{k})}\,|u_m(\mathbf{k})\rangle \quad \Longrightarrow \quad \Tr_h g(\mathbf{k}) \;\le\; \frac{C_0(N, \tau, R_{\mathrm{cut}}, A)^2}{\Delta_{\min}^2} \;\equiv\; M < \infty,
\end{equation}
bounds the rate of variation of $|u_1(\mathbf{k})\rangle$. Imposing $\sup_{\mathbf{k}}\Tr_h g(\mathbf{k}) \le M$ excludes bubbling spikes (Lemma~S2) and leads to two distinct limiting behaviors:
\begin{itemize}
  \item \textbf{At $|C|=1$:} Since no smooth $K=1$ state exists (Theorem~S1), any band obeying $\Tr_h g(\mathbf{k}) \le M$ satisfies a positive lower bound $K \ge 1 + \Delta(\tau, M) > 1$. Driving $K \to 1^+$ by increasing $R_{\mathrm{cut}}$ forces $\sup_{\mathbf{k}}\Tr_h g(\mathbf{k}) \to \infty$, accompanied by sharp Berry-curvature concentration [Figs.~2(a,b)].
  \item \textbf{At $|C|=2$:} Smooth $K=2$ bands exist. Under $\Tr_h g(\mathbf{k}) \le M$, a near-ideal band with $K = 2 + \epsilon$ ($\epsilon \ll 1$) cannot form a spike and remains close to an ideal $K=2$ projector $P_0(\mathbf{k})$. This stability is relevant because strictly finite-range, finite-band Hamiltonians approach $K \to |C|$ closely without attaining $K = |C|$ for $C \neq 0$ [Zhao, Ge, Ryu, and Yu, arXiv:2607.20624].
\end{itemize}

\textbf{2. Properties of ideal $|C|=2$ bands from the Weierstrass $\wp$-function.}
An ideal $C = +2$ band ($K = 2$) has $h^0(\mathcal{L}_2) = 2$. Choosing the momentum origin $z_0 = (k_{0x} + \tau k_{0y})/(2\pi)$ such that $\mathcal{L}_2 \simeq \mathcal{O}(2z_0)$ (meromorphic functions with at most a double pole at $z_0$), the space of global sections is spanned by $1$ and the Weierstrass elliptic function $\wp(z - z_0 \mid \tau)$. Clearing the double pole of $\wp(z-z_0|\tau)$ by multiplying by $\vartheta_1(z-z_0|\tau)^2$ expresses an $N$-band ideal $C=+2$ state in terms of two basis sections $\{\phi_1(z), \phi_2(z)\}$ and two linearly independent constant vectors $|\psi_A\rangle, |\psi_B\rangle \in \mathbb{C}^N$:
\begin{equation}
  |u(\mathbf{k})\rangle = \frac{1}{\|s(z)\|}\Bigl(\phi_1(z)\,|\psi_A\rangle + \phi_2(z)\,|\psi_B\rangle\Bigr), \qquad
  \frac{\phi_2(z)}{\phi_1(z)} = \wp(z - z_0 \mid \tau).
  \label{eq:weierstrass_state}
\end{equation}
The following properties follow from Eq.~\eqref{eq:weierstrass_state}:
\begin{enumerate}
  \item \textbf{Global $(N-2)$-state collapse:} For all $\mathbf{k}$, $|u(\mathbf{k})\rangle$ lies in $\mathrm{span}\{|\psi_A\rangle, |\psi_B\rangle\} \subset \mathbb{C}^N$ (so $\Phi(\BZ)$ lies in a projective line $\CP^1 \subset \CP^{N-1}$). Every internal state orthogonal to $\{|\psi_A\rangle, |\psi_B\rangle\}$ has zero overlap with $|u(\mathbf{k})\rangle$ throughout $\BZ$, and $\bar{\rho} = \int_{\BZ} P(\mathbf{k})\,\frac{d^2k}{(2\pi)^2}$ has rank $2$.
  \item \textbf{Antipodal state locking without inversion symmetry:} Because $\wp(w|\tau) = w^{-2} + \sum_{\omega\neq 0}[(w-\omega)^{-2} - \omega^{-2}]$ is even, $\wp(-\delta z \mid \tau) = \wp(+\delta z \mid \tau)$, the ratio $\phi_2/\phi_1$ agrees at $z_0 + \delta z$ and $z_0 - \delta z$, so $|u(\mathbf{k}_0 + \mathbf{q})\rangle$ and $|u(\mathbf{k}_0 - \mathbf{q})\rangle$ define the same projective state:
  \begin{equation}
    P(\mathbf{k}_0 + \mathbf{q}) = P(\mathbf{k}_0 - \mathbf{q}) \quad \Longleftrightarrow \quad \bigl|\langle u(\mathbf{k}_0 + \mathbf{q}) \mid u(\mathbf{k}_0 - \mathbf{q})\rangle\bigr| = 1 \qquad (\forall \mathbf{q} \in \BZ).
  \end{equation}
  The band energy can nevertheless break inversion symmetry, $E_1(\mathbf{k}_0 + \mathbf{q}) \neq E_1(\mathbf{k}_0 - \mathbf{q})$. In $H(\mathbf{k}) = E_1(\mathbf{k}) P(\mathbf{k}) + \sum_{m\ge 2} E_m(\mathbf{k}) P_m(\mathbf{k})$, adding an inversion-odd scalar term $\delta E_{\mathrm{odd}}(\mathbf{k})$ renders the dispersion asymmetric while the eigenstate projector $P(\mathbf{k})$ remains unchanged.
  \item \textbf{Four dark momenta at $E_\tau[2]$:} Both $g_{\mu\nu}(\mathbf{k})$ and $\Omega(\mathbf{k})$ are proportional to $|\partial_z(\phi_2/\phi_1)|^2 = |\wp'(z - z_0|\tau)|^2$ away from $\delta z = 0$ (where the local chart $w = 1/\wp(\delta z) = \delta z^2 + O(\delta z^6)$ likewise obeys $\partial_z w|_{\delta z = 0} = 0$). Since $\wp'(-\delta z) = -\wp'(\delta z)$, periodicity implies $\wp'(\delta z_*) = 0$ at $\delta z_* \in \{\frac{1}{2}, \frac{\tau}{2}, \frac{1+\tau}{2}\}$. Together with $\delta z_* = 0$, this yields four zeros $\mathbf{k}_* \in \mathbf{k}_0 + \{0, \frac{\mathbf{G}_1}{2}, \frac{\mathbf{G}_2}{2}, \frac{\mathbf{G}_1+\mathbf{G}_2}{2}\}$ where $g_{\mu\nu}(\mathbf{k}_*) = \Omega(\mathbf{k}_*) = 0$, causing interband electric-dipole matrix elements out of the band to vanish at those four momenta.
\end{enumerate}

\textbf{3. Stability of near-ideal $|C|=2$ bands ($K = 2 + \epsilon$).}
Varying the locking center $\mathbf{k}_0$, the active two-state subspace $\mathrm{span}\{|\psi_A\rangle, |\psi_B\rangle\} \subset \mathbb{C}^N$, and the $\mathrm{PGL}(2,\mathbb{C})$ basis mixing of $\{1, \wp(z-z_0|\tau)\}$ produces a smooth $4N$-real-parameter manifold $\mathcal{M}_{\mathrm{hol},2}$ of ideal states (derived in Part~B). For a near-ideal band with $K = 2 + \epsilon$ ($\epsilon \ll 1$), Eq.~(2) gives $\int_{E_\tau}\|(1-P_\epsilon)\partial_{\bar{z}}|u_\epsilon\rangle\|^2\,d^2z = \frac{\pi}{2}\epsilon$. Transverse coercivity of $K - 2$ orthogonal to $\mathcal{M}_{\mathrm{hol},2}$ bounds $\|P_\epsilon - P_0\|_{H^1}$ by $O(\sqrt{\epsilon})$ around a nearest ideal projector $P_0$. Because state overlaps and subspace occupations depend quadratically on projector deviations, both the $\BZ$-averaged antipodal locking defect $1 - \langle|\langle u_\epsilon(\mathbf{k}_0+\mathbf{q})|u_\epsilon(\mathbf{k}_0-\mathbf{q})\rangle|^2\rangle_{\BZ}$ and the occupation of the inactive $(N-2)$-dimensional subspace scale as $O(\epsilon)$, while the four quadratic zeros of $\Tr_h g_{P_0}$ persist under small $C^3$ projector perturbations as four local minima [Figs.~2(c,d)].

\subsection*{B. Mathematical Formulation and Proof}

A small trace defect $K[P_\epsilon] - |C| = \epsilon \ll 1$ alone in 2D does not exclude Sacks--Uhlenbeck energy concentration (even at $|C|=2$, an unconstrained sequence can approach the boundary of $\overline{\mathcal{M}}_{1,0}(\CP^{N-1}, 2)$ by pinching off a rational sphere). Regimes~I and~II are treated on the same footing under a uniform metric bound $\sup_{\mathbf{k}\in E_\tau} \Tr_h g(\mathbf{k}) \le M < \infty$. For gapped tight-binding Hamiltonians with fixed hopping range $R_{\mathrm{cut}}$, norm bound $\|H\|_{C^1(E_\tau)} \le A < \infty$ (equivalently $\|H\|_{L^\infty} \le A_0$ at fixed Fourier degree $R_{\mathrm{cut}}$ by Bernstein's inequality), and spectral gap $\Delta_{\min} > 0$, Cauchy's resolvent formula on local separating contours $\Gamma_{\mathbf{k}}$ enclosing $E_1(\mathbf{k})$ at distance $\ge \Delta_{\min}/2$,
\begin{equation}
  d P(\mathbf{k}) = \frac{1}{2\pi i}\oint_{\Gamma_{\mathbf{k}}}\bigl(\zeta I_N - H(\mathbf{k})\bigr)^{-1} \bigl(d H(\mathbf{k})\bigr) \bigl(\zeta I_N - H(\mathbf{k})\bigr)^{-1}\,d\zeta,
\end{equation}
gives $\|d P\|_{L^\infty(E_\tau)} \le C(N, R_{\mathrm{cut}}, A, \Delta_{\min})$ and hence $M < \infty$.

\textbf{Lemma S2 (Non-Bubbling Compactness Under a Bounded Quantum Metric).} \emph{Fix $\tau \in \mathbb{H}$, $d \in \mathbb{Z}_{\ge 0}$, and $M < \infty$, and let $\mathcal{F}_{d}(M)$ denote the class of smooth single-site rank-$1$ projectors $P: E_\tau \to \CP^{N-1}$ with $C(P) = +d$ and $\sup_{\mathbf{k}\in E_\tau} \Tr_h g_P(\mathbf{k}) \le M$ [for $C(P) = -d \le 0$, define $\mathcal{F}_{-d}(M)$ analogously and exchange $\partial_{\bar{z}} \leftrightarrow \partial_z$]. Let $P_n \in \mathcal{F}_d(M)$ satisfy $K[P_n] \to d$ (equivalently $\|(1-P_n)\partial_{\bar{z}}P_n\|_{L^2(E_\tau)} \to 0$). Then $P_n$ admits a subsequence converging uniformly in $C^0(E_\tau)$ and strongly in $H^1(E_\tau)$ to a smooth base-point-free holomorphic morphism $P_\infty \in \mathcal{M}_{\mathrm{hol},d}(E_\tau, \CP^{N-1}) \cap \mathcal{F}_d(M)$ of degree $d$.}

\emph{Proof.}
\begin{enumerate}
  \item \emph{Step 1 ($C^0$ and weak-$H^1$ convergence):} Since $\Tr_h g_P = \frac{1}{2}h^{\mu\nu}\Tr(\partial_\mu P\,\partial_\nu P) \le M$, $\{P_n\}$ obeys $\|d P_n\|_{L^\infty(E_\tau)} \le C_1(\tau)\sqrt{M}$. By the Arzel\`a--Ascoli and Banach--Alaoglu theorems on compact $E_\tau$, a subsequence $P_{n_k}$ converges uniformly in $C^0(E_\tau)$, weak-$*$ in $W^{1,\infty}(E_\tau)$, and weakly in $H^1(E_\tau)$ to $P_\infty \in W^{1,\infty}(E_\tau, \mathbb{C}^{N\times N})$ satisfying $P_\infty^2 = P_\infty = P_\infty^\dagger$ and $\Tr P_\infty = 1$ everywhere.
  \item \emph{Step 2 (Weak holomorphicity and Weyl regularity):} Uniform convergence $P_{n_k} \to P_\infty$ and weak-$L^2$ convergence $\partial_{\bar{z}}P_{n_k} \rightharpoonup \partial_{\bar{z}}P_\infty$ imply $(1-P_{n_k})\partial_{\bar{z}}P_{n_k} \rightharpoonup (1-P_\infty)\partial_{\bar{z}}P_\infty$ weakly in $L^2(E_\tau)$, so lower semicontinuity gives
  \begin{equation}
    \|(1-P_\infty)\partial_{\bar{z}}P_\infty\|_{L^2(E_\tau)}^2 \;\le\; \liminf_{k\to\infty}\|(1-P_{n_k})\partial_{\bar{z}}P_{n_k}\|_{L^2(E_\tau)}^2 = 0.
  \end{equation}
  Near any $z_* \in E_\tau$, $\Tr P_\infty(z_*) = 1$ gives $(P_\infty)_{\alpha\alpha}(z_*) \ge 1/N$ for some $\alpha$, and continuity gives $(P_\infty)_{\alpha\alpha}(z) \ge 1/(2N)$ on an open disk $B \ni z_*$. Set $f_\beta \equiv (P_\infty)_{\beta\alpha}/(P_\infty)_{\alpha\alpha} \in W^{1,\infty}(B, \mathbb{C})$ ($\beta = 1,\dots,N$, $f_\alpha \equiv 1$). Then $P_\infty = f f^\dagger / \|f\|^2$ on $B$, and differentiating a.e.\ gives $0 = (1-P_\infty)(\partial_{\bar{z}}P_\infty)f = (1-P_\infty)\partial_{\bar{z}}f$, so $\partial_{\bar{z}}f = \lambda f$. From $f_\alpha \equiv 1$ one has $\lambda = \partial_{\bar{z}}f_\alpha = 0$, hence $\partial_{\bar{z}}f_\beta = 0$ distributionally on $B$. By Weyl's lemma, each $f_\beta$ is holomorphic and $C^\infty$ on $B$, so $P_\infty \in C^\infty(E_\tau, \CP^{N-1})$ with $\sup_{\mathbf{k}}\Tr_h g_{P_\infty}(\mathbf{k}) \le M$.
  \item \emph{Step 3 (Chern number preservation):} For $k$ large enough that $\sup_{E_\tau}\mathrm{dist}_{\mathrm{FS}}(P_{n_k}, P_\infty) < r_{\mathrm{inj}}(\CP^{N-1})$, Fubini--Study geodesic interpolation $H_k(t,\mathbf{k}) = \exp_{P_\infty(\mathbf{k})}^{\mathrm{FS}}\bigl(t\,(\exp_{P_\infty(\mathbf{k})}^{\mathrm{FS}})^{-1}P_{n_k}(\mathbf{k})\bigr)$ ($t\in[0,1]$) provides a smooth homotopy between $P_\infty$ and $P_{n_k}$, giving $C(P_\infty) = C(P_{n_k}) = +d$ and $K[P_\infty] = d$.
  \item \emph{Step 4 (Strong $H^1$ convergence and $|C|=1$ lower bound):} Since $\|d P\|_{L^2(h)}^2 = 4\pi K[P]$, $\|P_{n_k}\|_{L^2}^2 + \|d P_{n_k}\|_{L^2(h)}^2 \to \|P_\infty\|_{L^2}^2 + \|d P_\infty\|_{L^2(h)}^2$, upgrading weak-$H^1$ convergence to strong $H^1(E_\tau)$ convergence (Radon--Riesz). For $d = |C| = 1$, $\mathcal{M}_{\mathrm{hol},1} = \emptyset$ (Theorem~S1) implies $\inf_{P \in \mathcal{F}_1(M)} (K[P] - 1) = \Delta(\tau, M) > 0$, so $K[P_n] \to 1^+$ requires $\sup_{\mathbf{k}} \Tr_h g_{P_n}(\mathbf{k}) \to \infty$. For $d = |C| = 2$, $\mathcal{M}_{\mathrm{hol},2} \cap \mathcal{F}_2(M)$ is nonempty and compact whenever $M > M_0(\tau) \equiv \inf_{P_0\in\mathcal{M}_{\mathrm{hol},2}}\sup_{\mathbf{k}}\Tr_h g_{P_0}(\mathbf{k})$. $\square$
\end{enumerate}

\textbf{Theorem S2 ($|C|=2$ Exact Structure and Bounded-Curvature Perturbative Stability).} \emph{For a fixed elliptic curve $E_\tau$, let $\mathcal{M}_{\mathrm{hol},2} \equiv \mathrm{Hol}_2(E_\tau, \CP^{N-1})$ ($N \ge 2$) denote the space of parameterized degree-$2$ holomorphic morphisms $\Phi: E_\tau \to \CP^{N-1}$ ($K = C = 2$). Every $\Phi \in \mathcal{M}_{\mathrm{hol},2}$ satisfies:}
\begin{enumerate}
  \item \emph{(Orbital collapse)} $\Phi_1, \dots, \Phi_N \in H^0(E_\tau, \mathcal{L}_2)$ with $\dim_{\mathbb{C}} H^0(E_\tau, \mathcal{L}_2) = 2$, confining $\Phi(E_\tau)$ to a projective line $\CP^1 \subset \CP^{N-1}$ so that $N-2$ eigenvalues of $\bar{\rho} = \int_{\BZ} P(\mathbf{k})\,\frac{d^2k}{(2\pi)^2}$ vanish.
  \item \emph{(Antipodal state locking)} Writing $\mathcal{L}_2 \simeq \mathcal{O}_{E_\tau}(2 z_0)$ ($z_0 \in E_\tau$ defined up to $E_\tau[2]$), the basis $\{1, \wp(z - z_0 | \tau)\}$ of $H^0(E_\tau, \mathcal{O}(2z_0))$ is even under $\delta z \mapsto -\delta z$, implying $\Phi(z_0 + \delta z) = \Phi(z_0 - \delta z)$ and $|\langle u(\mathbf{k}_0+\mathbf{q}) | u(\mathbf{k}_0-\mathbf{q})\rangle| = 1$ for all $\mathbf{q} \in \BZ$, even if $E(\mathbf{k}_0+\mathbf{q}) \neq E(\mathbf{k}_0-\mathbf{q})$.
  \item \emph{(Four dark momenta)} Since $\wp'(\delta z | \tau) = 0$ on $E_\tau[2]\setminus\{0\}$ and $w = 1/\wp(\delta z) = \delta z^2 + O(\delta z^6)$ obeys $\partial_z w(0) = 0$, $d\Phi = 0$ at all four points of $z_0 + E_\tau[2]$ (matching Riemann--Hurwitz $\deg R = 2d = 4$), giving $g_{\mu\nu}(\mathbf{k}_*) = \Omega(\mathbf{k}_*) = 0$.
  \item \emph{(Unobstructed moduli manifold of dimension $2N$ and Morse--Bott stability at $K = 2 + \epsilon$)} \emph{$\mathcal{M}_{\mathrm{hol},2} \subset C^\infty(E_\tau, \CP^{N-1})$ is a smooth unobstructed complex manifold of dimension $\dim_{\mathbb{C}}\mathcal{M}_{\mathrm{hol},2} = 2N$ ($\dim_{\mathbb{R}} = 4N$). For any $M > M_0(\tau)$, there exist $\epsilon_0(N, \tau, M) > 0$ and constants $C, C', C'', C_6$ depending on $(N, \tau, M)$ such that every smooth projector $P_\epsilon \in \mathcal{F}_2(M)$ with $K[P_\epsilon] = 2 + \epsilon$ ($0 \le \epsilon \le \epsilon_0$) admits a nearest tubular projection $P_0 \in \mathcal{M}_{\mathrm{hol},2} \cap \mathcal{F}_2(2M)$ (with center $\mathbf{k}_0 = \mathbf{k}_0(P_0)$) satisfying $\|P_\epsilon - P_0\|_{H^1(E_\tau)} \le C(N, \tau, M)\sqrt{\epsilon}$, $\BZ$-averaged locking defect}
  \begin{equation}
    \int_{\BZ} \Bigl(1 - \bigl|\langle u_\epsilon(\mathbf{k}_0+\mathbf{q}) \mid u_\epsilon(\mathbf{k}_0-\mathbf{q})\rangle\bigr|^2\Bigr)\frac{d^2q}{(2\pi)^2}
    = \frac{1}{2}\|P_\epsilon(\mathbf{k}_0+\cdot) - P_\epsilon(\mathbf{k}_0-\cdot)\|_{L^2}^2 \le 2\|P_\epsilon - P_0\|_{L^2}^2 \le C'(N, \tau, M)\, \epsilon,
    \label{eq:morse_bott_stability}
  \end{equation}
  \emph{pointwise bound $\|P_\epsilon - P_0\|_{L^\infty(E_\tau)} \le C_6(N, \tau, M)\epsilon^{1/4}$ (pointwise locking defect $O(\epsilon^{1/2})$), and $O(\epsilon)$ bound on the $N-2$ inactive eigenvalues of $\bar{\rho}_\epsilon$.}
\end{enumerate}

\emph{Proof of (4).} Parts~(1)--(3) were derived in Part~A. Part~(4) follows in four steps:

\emph{Step 4a (Deformation dimension and fibration structure of $\mathcal{M}_{\mathrm{hol},2}$):}
For $\Phi_0 \in \mathcal{M}_{\mathrm{hol},2}$ spanning $\ell = \mathbb{P}(V_{\Phi_0}) \in \Gr(2, N)$ ($\dim_{\mathbb{C}} V_{\Phi_0} = 2$), splitting the pullback tangent bundle into $T\ell \simeq \mathcal{O}_{\CP^1}(2)$ and $N_{\ell/\CP^{N-1}} \simeq \mathcal{O}_{\ell}(1)^{\oplus(N-2)}$ yields
\begin{equation}
  \Phi_0^* T\CP^{N-1} \;\simeq\; \Phi_0^* T\ell \oplus N_{\ell/\CP^{N-1}} \;\simeq\; \mathcal{L}_2^{\otimes 2} \oplus \mathcal{L}_2^{\oplus (N-2)}.
\end{equation}
Since $\deg \mathcal{L}_2^{\otimes 2} = 4 > 0$ and $\deg \mathcal{L}_2 = 2 > 0$, Serre duality ($K_{E_\tau} \simeq \mathcal{O}_{E_\tau}$) gives $H^1(E_\tau, \Phi_0^* T\CP^{N-1}) = 0$, so deformations are unobstructed with
\begin{equation}
  \dim_{\mathbb{C}} \mathcal{M}_{\mathrm{hol},2} = h^0(\mathcal{L}_2^{\otimes 2}) + (N-2)h^0(\mathcal{L}_2) = 4 + 2(N-2) = 2N \qquad (\dim_{\mathbb{R}} \mathcal{M}_{\mathrm{hol},2} = 4N).
\end{equation}
Each $\Phi \in \mathcal{M}_{\mathrm{hol},2}$ determines $[\mathcal{L}_2] = [\Phi^*\mathcal{O}_{\CP^{N-1}}(1)] \in \Pic^2(E_\tau)$ ($\dim_{\mathbb{C}} = 1$; $z_0$ in $\mathcal{L}_2 \simeq \mathcal{O}(2z_0)$ has a discrete $E_\tau[2]$ ambiguity, whereas $[\mathcal{L}_2]$ is unique) and $\ell = \mathrm{span}(\Phi(E_\tau)) \in \Gr(2,N)$ ($\dim_{\mathbb{C}} = 2(N-2)$). With $\mathcal{W} \to \Pic^2(E_\tau)$ the rank-$2$ Picard vector bundle ($\mathcal{W}_{[\mathcal{L}_2]} = H^0(E_\tau, \mathcal{L}_2)$) and $\mathcal{T}_2 \to \Gr(2,N)$ the tautological rank-$2$ subbundle, base-point-freeness identifies $\mathcal{M}_{\mathrm{hol},2}$ with the locally trivial fibration $\mathbb{P}\bigl(\mathrm{Iso}(\mathcal{W}^*, \mathcal{T}_2)\bigr) \xrightarrow{\pi} \Pic^2(E_\tau)\times\Gr(2,N)$, whose fibers identify freely and transitively with $\mathrm{PGL}(2,\mathbb{C})$ ($\dim_{\mathbb{C}} = 3$), matching $2(N-2) + 3 + 1 = 2N$.

\emph{Step 4b (Banach manifold chart and tubular neighborhood around $\mathcal{K}_M = \mathcal{M}_{\mathrm{hol},2}\cap\mathcal{F}_2(M)$):}
In $\mathcal{X} \equiv (H^1\cap C^0)(E_\tau, \CP^{N-1})$ with norm $\|\cdot\|_{H^1\cap C^0} = \|\cdot\|_{H^1(E_\tau)} + \|\cdot\|_{C^0(E_\tau)}$, finite-dimensionality of $T_{P_0}\mathcal{M}_{\mathrm{hol},2}$ ensures boundedness of the $L^2$-orthogonal projector $\Pi_{P_0}^{\parallel}$ on $L^2$, $H^1$, and $\mathcal{X}$. Define
\begin{equation}
  \mathcal{N}_{P_0}^{H^1} \equiv \bigl\{\xi \in H^1(E_\tau, P_0^* T\CP^{N-1}) : \langle \xi, \tau'\rangle_{L^2(E_\tau)} = 0\;\forall\tau' \in T_{P_0}\mathcal{M}_{\mathrm{hol},2}\bigr\}, \qquad \mathcal{N}_{P_0}^{\mathcal{X}} \equiv \mathcal{N}_{P_0}^{H^1} \cap C^0.
\end{equation}
Over the precompact open set $\mathcal{U} \equiv \{P_0 \in \mathcal{M}_{\mathrm{hol},2} : \sup_{\mathbf{k}}\Tr_h g_{P_0} < 2M\} \supset \mathcal{K}_M$ ($\overline{\mathcal{U}} \subset \mathcal{K}_{2M}$ compact by Lemma~S2), $E(P_0,\xi)(\mathbf{k}) \equiv \exp_{P_0(\mathbf{k})}^{\mathrm{FS}}(\xi(\mathbf{k}))$ ($\|\xi\|_{C^0} < r_0 < r_{\mathrm{inj}}(\CP^{N-1})$) is smooth into $\mathcal{X}$ with $dE_{(P_0,0)} = \mathrm{Id}$. By the Banach Inverse Function Theorem and compactness of $\mathcal{K}_M$, there exist $\rho_0(N, \tau, M) > 0$ and $\mathcal{T}_{\rho_0}(\mathcal{K}_M) \equiv \{P \in \mathcal{X} : \mathrm{dist}_{H^1\cap C^0}(P, \mathcal{K}_M) < \rho_0\}$ in which every $P$ decomposes uniquely as $P = \exp_{P_0}^{\mathrm{FS}}(\xi)$ with $P_0 \in \mathcal{U} \subset \mathcal{K}_{2M}$, $\xi \in \mathcal{N}_{P_0}^{\mathcal{X}}$, and $\|\xi\|_{H^1\cap C^0} \le C_2\,\mathrm{dist}_{H^1\cap C^0}(P, \mathcal{K}_M)$. By Lemma~S2, $\delta(\epsilon) \equiv \sup_{P_\epsilon \in \mathcal{F}_2(M),\, K[P_\epsilon]-2 \le \epsilon} \mathrm{dist}_{H^1\cap C^0}(P_\epsilon, \mathcal{K}_M) \to 0$ as $\epsilon \to 0^+$, so for $0 \le \epsilon \le \epsilon_0(N, \tau, M)$, $P_\epsilon \in \mathcal{T}_{\rho_0}(\mathcal{K}_M)$ with $\|\xi\|_{C^0} \le C_2\delta(\epsilon) < r_0$.

\emph{Step 4c (Uniform transverse coercivity over $\mathcal{K}_{2M}$):}
With $\bar{\partial}_J P \equiv (1-P)\partial_{\bar{z}}P$ ($\|\bar{\partial}_J P\|_{L^2(E_\tau, d^2z)}^2 = \frac{\pi}{2}(K[P] - C)$) and $\xi = \eta + \eta^\dagger$ ($\eta \equiv (1-P_0)\xi P_0$, $\|\xi\|_{\mathrm{F}} = \sqrt{2}\|\eta\|_{\mathrm{F}}$), the relation $(1-P_0)\partial_{\bar{z}}P_0 = 0$ [so $P_0(\partial_{\bar{z}}P_0) = \partial_{\bar{z}}P_0$ and $(\partial_{\bar{z}}P_0)P_0 = 0$] gives the linearized Cauchy--Riemann operator $L_{P_0}\xi \equiv (D_{P_0}\bar{\partial}_J)\xi = (1-P_0)\partial_{\bar{z}}\xi - \xi\partial_{\bar{z}}P_0$:
\begin{equation}
  L_{P_0}\xi = \partial_{\bar{z}}\eta + (\partial_{\bar{z}}P_0)\eta - \eta\,\partial_{\bar{z}}P_0.
\end{equation}
Since $\partial_{\bar{z}}$ is elliptic ($\|\nabla\eta\|_{L^2} \le C_\tau\|\partial_{\bar{z}}\eta\|_{L^2}$) and $\|\partial_{\bar{z}}P_0\|_{L^\infty} \le C_1'\sqrt{M}$ on $\mathcal{K}_{2M}$, every $P_0 \in \mathcal{K}_{2M}$ satisfies the G\aa rding estimate
\begin{equation}
  \|\nabla\xi\|_{L^2(E_\tau)} \;\le\; C_{\mathrm{G}}(\tau)\|L_{P_0}\xi\|_{L^2(E_\tau)} + C_{\mathrm{G}}'(\tau)\sqrt{M}\|\xi\|_{L^2(E_\tau)}.
\end{equation}
If no uniform $c_0(N, \tau, M) > 0$ satisfied $\|L_{P_0}\xi\|_{L^2} \ge c_0\|\xi\|_{H^1}$ for all $P_0 \in \mathcal{K}_{2M}$ and $\xi \in \mathcal{N}_{P_0}^{H^1}$, there would exist $P_{0,n} \in \mathcal{K}_{2M}$ and $\xi_n \in \mathcal{N}_{P_{0,n}}^{H^1}$ ($\|\xi_n\|_{H^1} = 1$, $\Pi_{P_{0,n}}^{\parallel}\xi_n = 0$) with $\|L_{P_{0,n}}\xi_n\|_{L^2} \to 0$. Compactness of $\mathcal{K}_{2M}$ and Rellich--Kondrachov compactness $H^1(E_\tau) \Subset L^2(E_\tau)$ give a subsequence with $P_{0,n_k} \to P_{0,\infty} \in \mathcal{K}_{2M}$ in $C^\infty$ ($\Pi_{P_{0,n_k}}^{\parallel} \to \Pi_{P_{0,\infty}}^{\parallel}$) and $\xi_{n_k} \rightharpoonup \xi_\infty$ weakly in $H^1$ and strongly in $L^2$. The G\aa rding estimate gives $\|\xi_\infty\|_{L^2} \ge (1 + C_{\mathrm{G}}'\sqrt{M})^{-1} > 0$, whereas $L_{P_{0,\infty}}\xi_\infty = 0$ and $\Pi_{P_{0,\infty}}^{\parallel}\xi_\infty = 0$ force $\xi_\infty = 0$, a contradiction. Thus $\|L_{P_0}\xi\|_{L^2(E_\tau)} \ge c_0(N, \tau, M)\|\xi\|_{H^1(E_\tau)}$ across $\mathcal{K}_{2M}$.

\emph{Step 4d (Nonlinear remainder, error bounds, and quasi-dark minima):}
The remainder $R_{P_0}(\xi) = \bar{\partial}_J(\exp_{P_0}^{\mathrm{FS}}\xi) - L_{P_0}\xi$ obeys $|R_{P_0}(\xi)| \le C_3(|\xi||\nabla\xi| + |\xi|^2|\nabla P_0|)$, so $\|R_{P_0}(\xi)\|_{L^2} \le C_4(M)\delta(\epsilon)\|\xi\|_{H^1}$. Choosing $\epsilon_0(N, \tau, M)$ such that $C_4(M)\delta(\epsilon) \le \frac{1}{2}c_0$ gives
\begin{equation}
  \frac{1}{2}c_0\|\xi\|_{H^1(E_\tau)} \;\le\; \|L_{P_0}\xi\|_{L^2} - \|R_{P_0}(\xi)\|_{L^2} \;\le\; \|\bar{\partial}_J P_\epsilon\|_{L^2(E_\tau)} = \sqrt{\frac{\pi}{2}\epsilon},
\end{equation}
yielding $\|P_\epsilon - P_0\|_{H^1(E_\tau)} \le C_5\|\xi\|_{H^1(E_\tau)} \le C(N, \tau, M)\sqrt{\epsilon}$. Since $P_0(\mathbf{k}_0+\mathbf{q}) = P_0(\mathbf{k}_0-\mathbf{q})$, the triangle inequality gives Eq.~\eqref{eq:morse_bott_stability}, and for any unit vector $e \perp V_{P_0}$ ($P_0 e = 0$), $\langle e|\bar{\rho}_\epsilon|e\rangle = \int_{\BZ}\|(P_\epsilon - P_0)e\|^2\frac{d^2k}{(2\pi)^2} \le C''(N, \tau, M)\epsilon$. Two-dimensional Gagliardo--Nirenberg interpolation between $\|P_\epsilon - P_0\|_{L^2} = O(\epsilon^{1/2})$ and $\|d P_\epsilon\|_{L^\infty} \le C_1\sqrt{M}$ yields $\|P_\epsilon - P_0\|_{L^\infty(E_\tau)} \le C_6(N, \tau, M)\epsilon^{1/4}$ and pointwise locking defect $\le 2\|P_\epsilon - P_0\|_{L^\infty}^2 = O(\epsilon^{1/2})$. At each ramification point $p \in z_0 + E_\tau[2]$, a local affine chart gives $f(z) = f(p) + a(z-p)^2 + O(|z-p|^3)$ ($a \neq 0$) and $\Tr_h g_{P_0}(z) = b|z-p|^2 + O(|z-p|^3)$ ($b > 0$), so each dark point is a nondegenerate quadratic minimum. Sufficiently small $C^3$ perturbations of $P_0$ yield $C^2$-close metric traces and preserve a unique local minimum in each of four disjoint disks around $z_0 + E_\tau[2]$ ($C^1$-closeness alone implies existence of a local minimum in each disk, while special non-ideal perturbations can preserve exact zeros). $\square$

\section{S3. Chiral Wronskian, the $9$ Pl\"ucker--Hesse Vortices at $|C|=3$, and Gauge-Invariant Lattice Detection}

\subsection*{A. Physical Derivation and Intuition}

\textbf{1. Nonvanishing quantum metric and inflection zeros at $|C|=3, N=3$.}
At $C = +3$ in a $3$-orbital single-site system ($N=3$), Riemann--Roch gives $h^0(\mathcal{L}_3) = 3$. When the three component sections $\{s_1(z), s_2(z), s_3(z)\}$ are linearly independent (equivalently $\mathrm{rank}(\bar{\rho}_1) = 3$, a linearly full band), $\Phi(\BZ)$ embeds into $\CP^2$ as a smooth plane cubic curve (given in inhomogeneous coordinates by the Weierstrass equation $Y^2 Z = 4X^3 - g_2 X Z^2 - g_3 Z^3$). Because a smooth plane cubic has no singular points, $\partial_z\Phi(z) \neq 0$ throughout $\BZ$, so $\Tr g(\mathbf{k}) > 0$ and $\Omega(\mathbf{k}) > 0$ at every momentum.

The plane-cubic embedding instead constrains second derivatives of the Bloch states. Although $\partial_z|u(\mathbf{k})\rangle$ is never parallel to $|u(\mathbf{k})\rangle$, there are isolated momenta where the second derivative $\partial_z^2|u(\mathbf{k})\rangle$ lies in $\mathrm{span}\{|u(\mathbf{k})\rangle, \partial_z|u(\mathbf{k})\rangle\}$. Geometrically, these are the inflection points (flexes) where the curve in $\CP^2$ has contact of order at least three with its tangent line. Linear dependence of these three $3$-component vectors is detected by the $3\times 3$ determinant (chiral Wronskian):
\begin{equation}
  W_+(\mathbf{k}) \equiv \det\bigl(|u(\mathbf{k})\rangle, \, \partial_z |u(\mathbf{k})\rangle, \, \partial_z^2 |u(\mathbf{k})\rangle\bigr), \qquad \partial_z = \frac{2\pi}{\bar{\tau}-\tau}(\bar{\tau}\partial_{k_x} - \partial_{k_y}).
\end{equation}

\textbf{2. Gauge covariance of $W_+(\mathbf{k})$ and total winding $3C$.}
Under a $\mathbf{k}$-dependent $U(1)$ gauge transformation $|u(\mathbf{k})\rangle \mapsto e^{i\theta(\mathbf{k})}|u(\mathbf{k})\rangle$, the three columns transform as
\begin{align}
  \text{Col.~1:} &\quad |u\rangle \;\mapsto\; e^{i\theta}|u\rangle, \nonumber\\
  \text{Col.~2:} &\quad \partial_z|u\rangle \;\mapsto\; e^{i\theta}\bigl[\partial_z|u\rangle + i(\partial_z\theta)|u\rangle\bigr], \nonumber\\
  \text{Col.~3:} &\quad \partial_z^2|u\rangle \;\mapsto\; e^{i\theta}\bigl[\partial_z^2|u\rangle + 2i(\partial_z\theta)\partial_z|u\rangle + (i\partial_z^2\theta - (\partial_z\theta)^2)|u\rangle\bigr].
\end{align}
Subtracting multiples of Column~1 from Columns~2 and~3, and then a multiple of Column~2 from Column~3, cancels all derivatives of $\theta(\mathbf{k})$ and leaves the prefactor $e^{3i\theta}$:
\begin{equation}
  W_+(\mathbf{k}) \;\longmapsto\; e^{+3i\theta(\mathbf{k})} W_+(\mathbf{k}).
\end{equation}
In analogy with a charge-$3$ complex field coupled to a background Berry gauge field $A_\mu(\mathbf{k})$ of flux $C$, any smooth $3$-orbital band with $C = +3$ and isolated Wronskian zeros (including $K > 3$) has net Wronskian winding $\sum_j w_j = +3C = +9$. At $K = 3$ ($C=+3$, linearly full), $W_+(\mathbf{k}) = \|s(z)\|^{-3}\det(s, \partial_z s, \partial_z^2 s)$ is holomorphic up to the positive factor $\|s\|^{-3} > 0$, excluding negative vortices ($n_- = 0$). Pl\"ucker's inflection formula and Abel's theorem place nine simple zeros ($w_j = +1$) at the $3\times 3$ Hesse coset $\mathbf{k}_0 + E_\tau[3]$ spaced by $\mathbf{G}_{1,2}/3$. Under $C^3$-small Hamiltonian perturbations (which control second derivatives of $|u\rangle$ in $C^1$), no vortex--antivortex pairs nucleate and $(n_+, n_-) = (9, 0)$ is preserved as the vortex positions shift continuously.

\textbf{3. Gauge-invariant quantities and discrete lattice detection.}
Because $W_+(\mathbf{k}) \mapsto e^{+3i\theta(\mathbf{k})} W_+(\mathbf{k})$ is gauge-covariant, its complex phase at a single $\mathbf{k}$ depends on the gauge choice. Introducing the projected derivatives $|D_z u\rangle \equiv (1-P)\partial_z|u\rangle$ and $|D_z^2 u\rangle \equiv (1-P)\partial_z|D_z u\rangle$ (under $u \mapsto e^{i\theta}u$, $|D_z^2 u\rangle$ acquires a term along $|D_z u\rangle$ that cancels in both $W_+ = \det(|u\rangle, |D_z u\rangle, |D_z^2 u\rangle)$ and the $2\times 2$ Gram determinant) yields
\begin{equation}
  |W_+(\mathbf{k})|^2 = \|D_z u(\mathbf{k})\|^2\,\|D_z^2 u(\mathbf{k})\|^2 - \bigl|\langle D_z u(\mathbf{k}) \mid D_z^2 u(\mathbf{k})\rangle\bigr|^2,
\end{equation}
which depends only on $P(\mathbf{k})$. The gauge-invariant quantities determined by $P(\mathbf{k})$ are the modulus $|W_+(\mathbf{k})|$, its zero locus $\{|W_+(\mathbf{k})| = 0\}$, and its quantized plaquette winding numbers $w_\square \in \mathbb{Z}$. Adapting the Fukui--Hatsugai--Suzuki (FHS) lattice Chern-number construction [J.~Phys.~Soc.~Jpn.\ \textbf{74}, 1674 (2005)], we cancel grid phases at $\mathbf{k}$ and $\mathbf{k}+\delta\mathbf{k}_\mu$ using the cube of the overlap link variable $U_\mu(\mathbf{k}) = \langle u(\mathbf{k})|u(\mathbf{k}+\delta\mathbf{k}_\mu)\rangle / |\langle u(\mathbf{k})|u(\mathbf{k}+\delta\mathbf{k}_\mu)\rangle|$:
\begin{equation}
  \Delta\Phi_\mu(\mathbf{k}) \equiv \arg\Bigl( W_+(\mathbf{k})^* \, W_+(\mathbf{k}+\delta\mathbf{k}_\mu) \, [U_\mu(\mathbf{k})^*]^3 \Bigr) \in (-\pi, \pi],
  \label{eq:covariant_link}
\end{equation}
which is gauge-invariant on each link; summing around a plaquette $\square$ and adding $3F_\square$ gives an integer $w_\square \in \mathbb{Z}$. Relating $W_+(\mathbf{k}) = 0$ to nodes of specific two-photon or second-harmonic optical susceptibilities additionally requires accounting for conduction-band energy splittings $E_{2,3}(\mathbf{k}) - E_1(\mathbf{k})$ and velocity matrix elements.

\subsection*{B. Mathematical Formulation and Proof}

\textbf{Proposition S3 (Gauge Covariance, Torsion Flex Positions at $K=3$, and Count Persistence at $K>3$).}
\begin{enumerate}
  \item \emph{(Gauge covariance and bundle index)} For any smooth rank-$1$ projector in three orbitals on oriented $T^2$ ($dk_x\wedge dk_y > 0$) with local unit frame $|u(\mathbf{k})\rangle \in \mathbb{C}^3$, $W_+(\mathbf{k}) = \det(|u\rangle, \partial_z|u\rangle, \partial_z^2|u\rangle)$ transforms under $|u\rangle \mapsto e^{i\theta}|u\rangle$ as $W_+ \mapsto e^{+3i\theta}W_+$. With $e^*(\mathbf{k}) = \langle u(\mathbf{k})|$ the dual frame of $\mathcal{E}_{\mathrm{Bloch}}^\vee$, $\Sigma(\mathbf{k}) \equiv W_+(\mathbf{k})\,[e^*(\mathbf{k})]^{\otimes 3}$ is a smooth global section of $(\mathcal{E}_{\mathrm{Bloch}}^\vee)^{\otimes 3}$, whose first Chern number is $\int_{\BZ} c_1((\mathcal{E}_{\mathrm{Bloch}}^\vee)^{\otimes 3}) = -3\int_{\BZ} c_1(\mathcal{E}_{\mathrm{Bloch}}) = +3C$. Whenever the zeros of $W_+(\mathbf{k})$ are isolated, their counterclockwise winding numbers satisfy $\sum_j w_j = +3C$ [for $C < 0$, replacing $\partial_z \to \partial_{\bar{z}}$ defines $W_-(\mathbf{k})$ with $\sum_j w_j = +3C = -3|C|$, having $9$ simple anti-holomorphic zeros of winding $w_j = -1$ at $K = 3, C = -3$ when linearly full ($r = 3$)].
  \item \emph{(Linear fullness, nine simple zeros, and $E_\tau[3]$ Hesse coset at $K=3$)} At $K = 3$ ($C = +3$, $|u(z)\rangle = s(z)/\|s(z)\|$ with base-point-free $s_1, s_2, s_3 \in H^0(E_\tau, \mathcal{L}_3)$), $h^0(\mathcal{L}_3) = 3$ admits a degenerate $\mathrm{rank}(\bar{\rho}_1) = 2$ boundary locus where $\dim_{\mathbb{C}}\mathrm{span}\{s_1,s_2,s_3\} = 2$ (a $3{:}1$ branched cover $E_\tau \to \CP^1 \subset \CP^2$ of total ramification weight $6$, not necessarily six distinct points, with $W_+ \equiv 0$). Assuming the band is linearly full ($\{s_1, s_2, s_3\}$ spans $H^0(E_\tau, \mathcal{L}_3)$, equivalent to $\mathrm{rank}(\bar{\rho}_1) = 3$, open and dense in $\mathcal{M}_{\mathrm{hol},3}(E_\tau, \CP^2)$), very-ampleness of $\mathcal{L}_3$ ($\deg\mathcal{L}_3 = 3 \ge 2g+1$) ensures that $\Phi = [s_1:s_2:s_3]: E_\tau \hookrightarrow \CP^2$ is a smooth plane-cubic embedding ($\Tr_h g > 0$ everywhere). Since $K_{E_\tau} \simeq \mathcal{O}_{E_\tau}$, $\widetilde{W}(z) \equiv \det(s(z), \partial_z s(z), \partial_z^2 s(z)) \in H^0(E_\tau, \mathcal{L}_3^{\otimes 3})\setminus\{0\}$ has degree $\deg(\mathcal{L}_3^{\otimes 3}) = 9$ ($n_- = 0$). Furthermore, $\widetilde{W}(p) = 0$ holds if and only if the tangent line $H_p \subset \CP^2$ at $\Phi(p)$ has contact order $\ge 3$ with $\Phi(E_\tau)$, so $3[p] \sim D_{\mathcal{L}_3}$ in $\Pic^3(E_\tau)$. Writing $D_{\mathcal{L}_3} \sim [a_1] + [a_2] + [a_3]$ with $S_0 \equiv a_1 + a_2 + a_3 \in E_\tau$, Abel's theorem gives $3p \equiv S_0 \pmod{\mathbb{Z}+\tau\mathbb{Z}}$. Because $[3]: E_\tau \to E_\tau$ is an unramified isogeny of degree $3^2 = 9$, there are exactly nine distinct solutions forming $p \in p_0 + E_\tau[3]$ ($3p_0 \equiv S_0$), so all nine zeros are simple ($w_j = +1$).
  \item \emph{(Net index $+9$ versus open $C^3$-Hamiltonian neighborhood preserving $(n_+, n_-) = (9, 0)$ at $K > 3$)} At $K > 3$ ($C = +3$), any smooth $C^2$ band with isolated Wronskian zeros satisfies $\sum_j w_j = +9$. Near a gapped ideal cubic Hamiltonian $H_0 \in C^\infty(E_\tau, \mathcal{H}_3)$ (gap $\Delta_0 > 0$), Cauchy's resolvent integral on local separating contours $\Gamma_{\mathbf{k}}$ makes $H \mapsto P_H$ smooth from $\{H \in C^3(E_\tau, \mathcal{H}_3) : \|H - H_0\|_{C^0} < \Delta_0/4\}$ into $C^3(E_\tau, \mathcal{H}_3)$ with $\|P_H - P_0\|_{C^3} \le C_1\|H - H_0\|_{C^3}$, giving $\|W_H^{(\alpha)} - W_0^{(\alpha)}\|_{C^1(\overline{U_\alpha})} \le C_2\|H - H_0\|_{C^3(E_\tau)}$ in local smooth unit frames $|u_H^{(\alpha)}\rangle$. Because each zero $z_j^{(0)}$ of $W_0^{(\alpha)}$ is simple with real Jacobian $\det_{\mathbb{R}} D_{\mathbf{k}} W_0^{(\alpha)}(z_j^{(0)}) = \frac{\mathrm{Im}\,\tau}{4\pi^2}\,|\partial_z W_0^{(\alpha)}(z_j^{(0)})|^2 > 0$ and $|W_0^{(\alpha)}| \ge m_0 > 0$ outside disjoint disks $\bigcup_{j=1}^9 B_r(z_j^{(0)})$, the $C^1$ Implicit Function Theorem provides $\eta_0(H_0) > 0$ such that every $H$ with $\|H - H_0\|_{C^3(E_\tau)} < \eta_0(H_0)$ preserves $(n_+, n_-) = (9, 0)$ with one simple zero inside each disk. $\square$
\end{enumerate}

\textbf{Discrete lattice plaquette identity.} Let an $M\times M$ momentum mesh satisfy: (i)~$W_+(\mathbf{k}) \neq 0$ at every grid vertex, (ii)~$\langle u(\mathbf{k})|u(\mathbf{k}+\delta\mathbf{k}_\mu)\rangle \neq 0$ on every grid link, and (iii)~no link or plaquette phase in Eq.~\eqref{eq:covariant_link} or $F_\square$ lies on the negative real axis ($\arg = \pi \pmod{2\pi}$). With $U_\mu(\mathbf{k}) = \langle u(\mathbf{k})|u(\mathbf{k}+\delta\mathbf{k}_\mu)\rangle / |\langle u(\mathbf{k})|u(\mathbf{k}+\delta\mathbf{k}_\mu)\rangle|$, the counterclockwise FHS Berry flux $F_\square = \arg(U_x(\mathbf{k}) U_y(\mathbf{k}+\delta\mathbf{k}_x) U_x(\mathbf{k}+\delta\mathbf{k}_y)^* U_y(\mathbf{k})^*) \in (-\pi, \pi)$ defines $C_{\mathrm{mesh}} \equiv \frac{1}{2\pi}\sum_{\square\in\BZ} F_\square$ ($= +C$ once the mesh resolves $P$). Writing $W_+(\mathbf{k}) = |W_+(\mathbf{k})|e^{i\psi(\mathbf{k})}$ and $U_\mu(\mathbf{k}) = e^{i\mathcal{A}_\mu(\mathbf{k})}$ in Eq.~\eqref{eq:covariant_link} gives $\Delta\Phi_\mu(\mathbf{k}) = \psi(\mathbf{k}+\delta\mathbf{k}_\mu) - \psi(\mathbf{k}) - 3\mathcal{A}_\mu(\mathbf{k}) + 2\pi n_\mu(\mathbf{k})$ ($n_\mu \in \mathbb{Z}$) and $F_\square = \sum_{\partial\square}\mathcal{A}_\mu - 2\pi m_\square$ ($m_\square \in \mathbb{Z}$). Summing around $\partial\square$ cancels $\psi$ and $\mathcal{A}_\mu$, showing that
\begin{equation}
  w_\square \equiv \frac{1}{2\pi}\Bigl(\sum_{\ell \in \partial\square} \Delta\Phi_\ell \;+\; 3 F_\square\Bigr) = \sum_{\ell\in\partial\square} n_\ell - 3 m_\square \;\in\; \mathbb{Z}
  \label{eq:exact_plaquette_vortex}
\end{equation}
is an exact integer on every plaquette (rounding residual at machine precision, $\sim 2.2\times 10^{-16}$ in double-precision arithmetic, while continuum vortex identification also requires mesh convergence) satisfying $\sum_{\square\in\BZ} w_\square = 3 C_{\mathrm{mesh}}$.

\emph{Remark (Gaussian curvature of the quantum metric at $K = C = 3, r = 3$).} In the linearly full ideal limit $|u(z)\rangle = s(z)/\|s(z)\|$, the induced Fubini--Study quantum metric in complex coordinate $z$ has line element $ds^2 = a(z)\,|dz|^2$ with $a(z) = \|(1-P)\partial_z u\|^2 = \|s\wedge\partial_z s\|^2/\|s\|^4 > 0$. Applying the local Pl\"ucker identities $\partial_z\partial_{\bar{z}}\ln\|s\|^2 = a$ and $\partial_z\partial_{\bar{z}}\ln\|s\wedge\partial_z s\|^2 = \|s\|^2|\widetilde{W}|^2/\|s\wedge\partial_z s\|^4$ [Griffiths and Harris, \emph{Principles of Algebraic Geometry} (Wiley, 1978); Liu \emph{et al.}, Phys.\ Rev.\ X \textbf{15}, 031019 (2025)] with $|W_+|^2 = |\widetilde{W}|^2/\|s\|^6$ gives the Gaussian curvature $\mathcal{K}_{\mathrm{Gauss}}(z) = -(2/a)\,\partial_z\partial_{\bar{z}}\ln a = 4 - 2|W_+(z)|^2/a(z)^3 \le 4$. Hence, in the ideal limit, the nine simple zeros of $W_+$ coincide with the points where $\mathcal{K}_{\mathrm{Gauss}}$ attains its upper bound $4$ (which are distinct from maxima of the Berry curvature).

\section{S4. Atiyah Rank-$2$ Bundle Stability and Subband-Splitting Penalty Without a Pointwise Metric Bound}

\subsection*{A. Physical Derivation and Intuition}

\textbf{1. Absence of ideal single-band splittings of the rank-$2$ complement.}
Consider a $3$-orbital ideal cubic band whose lowest projector $P_1(\mathbf{k}) = |u_1(\mathbf{k})\rangle\langle u_1(\mathbf{k})|$ has $C(P_1) = +3$, $K[P_1] = 3$, and $\mathrm{rank}(\bar{\rho}_1) = 3$. The remaining two bands span the orthogonal complement $P_{12}(\mathbf{k}) = I_3 - P_1(\mathbf{k})$ with $C(P_{12}) = -3$ and Grassmannian weight $K[P_{12}] = 3$. We examine whether a gap-opening perturbation can split $P_{12}(\mathbf{k}) = P_a(\mathbf{k}) + P_b(\mathbf{k})$ into two orthogonal rank-$1$ bands ($P_a P_b = 0$, $C_a + C_b = -3$) achieving $K[P_a] + K[P_b] = 3$.

Since $K[P_{a,b}] \ge |C_{a,b}|$, equality $K[P_a] + K[P_b] = 3$ requires same-sign Chern numbers ($C_{a,b} \le 0$, leaving $(C_a, C_b) = (0, -3)$ or $(-1, -2)$) together with anti-holomorphicity $(1-P_{a,b})\partial_z|u_{a,b}\rangle = 0$. Although both Chern-number pairs are topologically admissible on $T^2$, neither splitting satisfies the ideality condition:
\begin{itemize}
  \item \textbf{Case $(C_a, C_b) = (0, -3)$:} $K[P_a] = 0$ implies $g_{\mu\nu}^{(a)}(\mathbf{k}) = 0$, so $|u_a(\mathbf{k})\rangle = |w_*\rangle$ is independent of $\mathbf{k}$, forcing $|u_1(\mathbf{k})\rangle \perp |w_*\rangle$ throughout $\BZ$ and contradicting $\mathrm{rank}(\bar{\rho}_1) = 3$.
  \item \textbf{Case $(C_a, C_b) = (-1, -2)$:} Subband $a$ would be a single-site band with $|C_a| = 1$ and $K[P_a] = 1$, which is excluded by Theorem~S1.
\end{itemize}

\textbf{2. Mumford stability of the quotient bundle and positive splitting penalty.}
Both cases reflect the holomorphic structure of the rank-$2$ quotient bundle $\mathcal{Q}$ associated with $P_{12}(\mathbf{k})$, which has degree $\deg\mathcal{Q} = 3$ and Mumford slope $\mu(\mathcal{Q}) = \deg\mathcal{Q}/\mathrm{rank}\,\mathcal{Q} = 3/2$. When $P_{12} = P_a + P_b$ splits orthogonally into two anti-holomorphic rank-$1$ projectors, orthogonality ensures that $\bar{\partial}_{\mathcal{Q}}$ preserves both summands and induces a holomorphic direct-sum decomposition of $\mathcal{Q}$ [derived in Theorem~S4(2)]. Because $\gcd(2, 3) = 1$, Atiyah's classification on an elliptic curve [Proc.\ London Math.\ Soc.\ \textbf{7}, 414 (1957)] shows that $\mathcal{Q}$ is the unique Mumford-stable rank-$2$ bundle (up to isomorphism) with determinant $\mathcal{L}_3$: every holomorphic line subbundle $\mathcal{L} \subset \mathcal{Q}$ satisfies $\deg\mathcal{L} \le 1 < 3/2$, excluding any holomorphic direct-sum decomposition. Proposition~S4 combines this indecomposability with the Grassmannian internal-block metric nonadditivity identity [Mera and Mitscherling, Phys.\ Rev.\ B \textbf{106}, 165133 (2022)] to show that any smooth orthogonal splitting $Q' = A + B$ of a rank-$2$ projector $L^2$-close to $P_{12}$ ($C(Q') = -3$) satisfies $K[A] + K[B] - 3 \ge c > 0$, without assuming a pointwise upper bound on the subband quantum metrics. In the $R_{\mathrm{cut}}=2$ tight-binding model, variational searches give excess weights $1.68$ and $3.06$ in the two sectors; these serve as finite-range numerical benchmarks rather than analytical values of $c$.

\subsection*{B. Mathematical Formulation and Proof}

\textbf{Theorem S4 (Mumford Stability of $\mathcal{Q}$ and Holomorphic Equivalence with $\mathrm{im}\,P_{12}$).} \emph{Let $P_1(z)$ be a linearly full ideal $3$-band projector with $C(P_1) = +3$ and $K[P_1] = 3$ ($\mathrm{rank}(\bar{\rho}_1) = 3$), and let $P_{12}(z) = I_3 - P_1(z)$ ($C(P_{12}) = -3$, $K[P_{12}] = 3$) be its rank-$2$ Hermitian complement ($\mathcal{S}^\perp \equiv \mathrm{im}\,P_{12}$, $\mathcal{S} \equiv \mathrm{im}\,P_1 \simeq \mathcal{L}_3^\vee$) [if $\mathrm{rank}(\bar{\rho}_1) = 2$, $\Phi(E_\tau) \subset \CP^1$ and $\mathcal{Q} \simeq \mathcal{O}_{E_\tau} \oplus \mathcal{L}_3$ splits]:}
\begin{enumerate}
  \item \emph{(Mumford stability and fixed-determinant uniqueness of $\mathcal{Q}$)} In the holomorphic short exact sequence
  \begin{equation}
    0 \longrightarrow \mathcal{L}_3^\vee \longrightarrow \mathcal{O}_{E_\tau}^{\oplus 3} \xrightarrow{\;\;\pi\;\;} \mathcal{Q} \longrightarrow 0,
  \end{equation}
  $\mathcal{Q}$ has rank $2$, degree $\deg\mathcal{Q} = +3$, slope $\mu(\mathcal{Q}) = 3/2$, and determinant $\det\mathcal{Q} \simeq \mathcal{L}_3$. For any saturated rank-$1$ holomorphic subbundle $\mathcal{L} \subset \mathcal{Q}$, the torsion-free line-bundle quotient $\mathcal{Q}/\mathcal{L}$ is globally generated via $\mathcal{O}_{E_\tau}^{\oplus 3} \twoheadrightarrow \mathcal{Q} \twoheadrightarrow \mathcal{Q}/\mathcal{L}$. On $E_\tau$, a globally generated line bundle cannot have degree $< 0$ or degree $1$, while $\deg(\mathcal{Q}/\mathcal{L}) = 0 \Rightarrow \mathcal{Q}/\mathcal{L} \simeq \mathcal{O}_{E_\tau}$ would yield a nonzero constant linear form annihilating $(s_1, s_2, s_3)$, contradicting linear fullness. Thus $\deg(\mathcal{Q}/\mathcal{L}) \ge 2$ and $\deg \mathcal{L} = 3 - \deg(\mathcal{Q}/\mathcal{L}) \le 1 < 3/2 = \mu(\mathcal{Q})$, proving strict Mumford stability. By Atiyah's classification for $\gcd(2,3) = 1$, $\det: \mathcal{E}_{E_\tau}(2,3) \to \Pic^3(E_\tau)$ is a bijection, so $\mathcal{Q}$ is the unique stable rank-$2$ bundle up to isomorphism with determinant $\mathcal{L}_3$ (twisting by $\Pic^0(E_\tau)[2]$ leaves its isomorphism class unchanged).
  \item \emph{(Holomorphic bundle isomorphism with $\mathrm{im}\,P_{12}$, excluding ideal splittings)} Restricting $\pi$ to $\mathcal{S}^\perp = \mathrm{im}\,P_{12}$ yields a $C^\infty$ bundle isomorphism $\pi|_{\mathcal{S}^\perp}: \mathcal{S}^\perp \xrightarrow{\sim} \mathcal{Q}$ (inverse $P_{12}$) transferring $\bar{\partial}_{\mathcal{Q}}$ to $P_{12}\circ\bar{\partial}$, so $(\mathcal{S}^\perp, P_{12}\circ\bar{\partial})$ and $(\mathcal{Q}, \bar{\partial}_{\mathcal{Q}})$ are isomorphic as holomorphic vector bundles. Any smooth orthogonal splitting $P_{12} = P_a + P_b$ with $K[P_a] + K[P_b] = |C_a| + |C_b| = 3$ ($C_{a,b} \le 0$) satisfies $(1-P_{a,b})\partial_z P_{a,b} = 0$, whose Hermitian adjoint $(\partial_{\bar{z}}P_b)(1-P_b) = 0$ right-multiplied by $P_a = (1-P_b)P_a$ gives $(\partial_{\bar{z}}P_b)P_a = (\partial_{\bar{z}}P_a)P_b = 0$. Then $\bar{\partial}_{\mathcal{Q}} = (P_a\circ\bar{\partial}) \oplus (P_b\circ\bar{\partial})$ decomposes $\mathcal{Q}$ holomorphically, contradicting Part~(1). $\square$
\end{enumerate}

\textbf{Proposition S4 (Positive Splitting Penalty for the Cubic Complement Without a Pointwise Metric Bound).} \emph{Let $Q = P_{12} = I_3 - P_1$ be the rank-$2$ complement of a linearly full ideal plane cubic ($K[Q] = 3$, $C(Q) = -3$). Without assuming a pointwise upper bound on subband metrics, there exist $\delta_0(Q, h) > 0$ and $c(Q, h) > 0$ such that every smooth orthogonal rank-$1$ splitting $Q' = A + B$ ($AB = 0$, $C(Q') = -3$) satisfying $\|Q' - Q\|_{L^2(\BZ)} \le \delta_0$ obeys}
\begin{equation}
  K[A] + K[B] - 3 \;\ge\; c(Q, h) \;>\; 0.
  \label{eq:splitting_penalty}
\end{equation}

\emph{Proof.} For any fixed-rank projector $R$, the Grassmannian weight $K[R] \equiv (4\pi)^{-1}\int_{\BZ} h^{\mu\nu}\Tr(\partial_\mu R\,\partial_\nu R)\sqrt{\det h}\,d^2k$ satisfies $K[R] \ge |C(R)|$. For an orthogonal decomposition $Q' = A + B$ ($A^2 = A, B^2 = B, AB = 0$), expanding $dA$ and $dB$ in the three orthogonal blocks $\{A, B, I_3 - Q'\}$ cancels the internal off-diagonal blocks $X_\mu \equiv B(\partial_\mu A)A = -(\partial_\mu B)A$ in $dQ' = dA + dB$ while counting their squared Frobenius norms four times in $\Tr(\partial_\mu A\partial_\nu A + \partial_\mu B\partial_\nu B)$, giving
\begin{equation}
  K[A] + K[B] - K[Q'] = \frac{1}{\pi}\int_{\BZ} h^{\mu\nu}\,\mathrm{Re}\,\Tr\bigl(X_\mu^\dagger X_\nu\bigr)\sqrt{\det h}\,d^2k \;\ge\; 0, \qquad X_\mu = B(\partial_\mu A)A.
  \label{eq:internal_metric}
\end{equation}
If Eq.~\eqref{eq:splitting_penalty} failed, there would exist smooth orthogonal rank-$1$ splittings $Q_n = A_n + B_n$ with $C(Q_n) = -3$, $\|Q_n - Q\|_{L^2} \to 0$, and $K[A_n] + K[B_n] \to 3$. From $3 = |C(Q_n)| \le K[Q_n] \le K[A_n] + K[B_n] \to 3$, Eq.~\eqref{eq:internal_metric} implies $\|B_n(dA_n)A_n\|_{L^2} \to 0$ and bounds $\{A_n\}, \{B_n\}$ in $H^1(E_\tau) \cap L^\infty(E_\tau)$. By Rellich--Kondrachov compactness, a subsequence converges weakly in $H^1$, strongly in $L^2$, and pointwise a.e.\ to orthogonal rank-$1$ projectors $A, B$ with $A + B = Q$. Testing against smooth matrix fields gives $B_n(dA_n)A_n \rightharpoonup B(dA)A$ weakly in $L^2$, so $B(dA)A = 0$ a.e.\ and $Q(dA)Q = 0$ a.e. Differentiating $QA = A = AQ$ in distributions gives
\begin{equation}
  dA = (dQ)A + A(dQ).
  \label{eq:parallel_limit}
\end{equation}
Since $Q \in C^\infty$ and $A \in L^\infty$, Eq.~\eqref{eq:parallel_limit} implies $A \in W^{1,\infty}(E_\tau)$ and, by repeated differentiation, $A, B \in C^\infty(E_\tau)$. For $\psi \in \Gamma(E_\tau, \mathrm{im}\,A)$ ($A\psi = \psi$), $B\,d\psi = B(dA)\psi = 0$, so $Q\circ d$ (whose $(0,1)$ part is $\bar{\partial}_{\mathcal{Q}}$) preserves $\mathrm{im}\,A$ and $\mathrm{im}\,B$, splitting $\mathcal{Q}$ holomorphically and contradicting Theorem~S4(1). $\square$

\emph{Numerical benchmark.} In the $R_{\mathrm{cut}}=2$, $\tau=i$ near-ideal cubic model, variational optimization over short-range subband-splitting perturbations yields $K_a + K_b - 3 \approx 1.68$ for $(C_a, C_b) = (0,-3)$ and $\approx 3.06$ for $(-1,-2)$. These finite-range values do not determine the analytical constant $c(Q,h)$.

\section{S5. Oblique Complex Modulus $\tau$ and Point-Group Symmetry Tests}

\subsection*{A. Physical Derivation and Intuition}

\begin{figure}[h]
  \centering
  \includegraphics[width=0.92\textwidth]{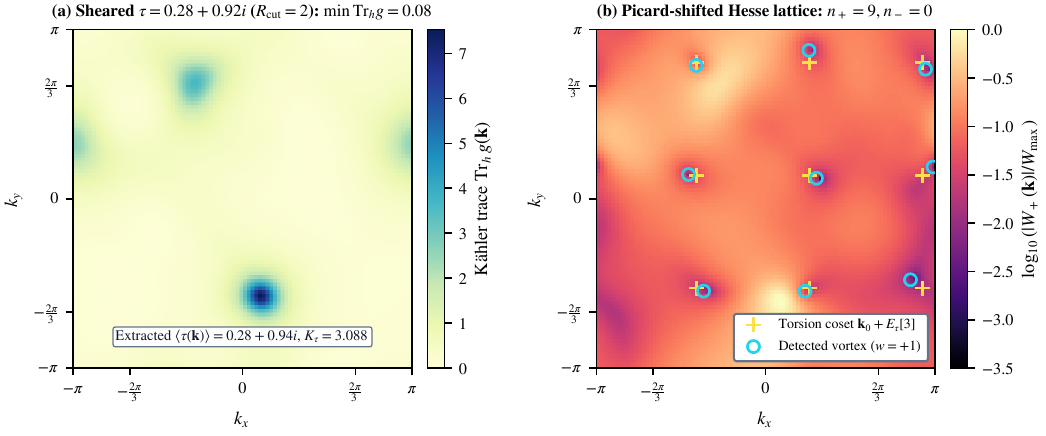}
  \caption{Short-range ($R_{\mathrm{cut}}=2$) $3$-band tight-binding simulation of a $C=+3$ band with oblique modulus $\tau = 0.28 + 0.92i$ and Picard shift $S_0 = 0.39 + 0.21\tau$ on $[-\pi, \pi)^2$, showing an $\approx 84.4\%$ minimum max-norm discrepancy across all $15$ nontrivial constant-basis operations in $D_4 \times \{1,\mathcal{T}\}$. (a) Sampled trace $\Tr_h g(\mathbf{k})$ ($\min_{\mathrm{mesh}} \Tr_h g = 0.082$, $K_\tau = 3.088$), with mean local estimate $\langle\tau_{\mathrm{est}}(\mathbf{k})\rangle = 0.28 + 0.94i$ from Eq.~\eqref{eq:tau_extract}. (b) Chiral Wronskian $\log_{10}(|W_+(\mathbf{k})|/W_{\max})$ showing $(n_+, n_-) = (9, 0)$ plaquette vortices (cyan circles) near the Abel-theorem torsion coset $\mathbf{k}_0 + E_\tau[3]$ (yellow crosses).}
  \label{fig:figS1}
\end{figure}

To verify that the nine Hesse vortices and nonvanishing quantum metric do not depend on square-lattice ($C_4$ or reflection) symmetries, we construct a short-range ($R_{\mathrm{cut}} = 2$) $3$-band tight-binding Hamiltonian $H_{\mathrm{TB}}(\mathbf{k})$ using an oblique modulus $\tau = 0.28 + 0.92i$ and a nonzero Picard shift $S_0 = 0.39 + 0.21\tau$:
\begin{enumerate}
  \item \textbf{Local estimator of $\tau$ from $g_{\mu\nu}(\mathbf{k})$:}
  For an ideal holomorphic band in $z = (k_x + \tau k_y)/(2\pi)$, $\partial_{k_y}|u\rangle = \tau\,\partial_{k_x}|u\rangle$ modulo $|u\rangle$, so
  \begin{equation}
    \begin{pmatrix} g_{xx}(\mathbf{k}) & g_{xy}(\mathbf{k}) \\ g_{xy}(\mathbf{k}) & g_{yy}(\mathbf{k}) \end{pmatrix}
    = \alpha(\mathbf{k}) \begin{pmatrix} 1 & \mathrm{Re}\,\tau \\ \mathrm{Re}\,\tau & |\tau|^2 \end{pmatrix}, \qquad \alpha(\mathbf{k}) = \frac{1}{4\pi^2}\|(1-P)\partial_z|u\rangle\|^2 > 0.
  \end{equation}
  The scalar $\alpha(\mathbf{k})$ cancels in $g_{xy}/g_{xx} = \mathrm{Re}\,\tau$ and $\sqrt{g_{xx}g_{yy} - g_{xy}^2}/g_{xx} = \mathrm{Im}\,\tau$, defining a local estimator $\tau_{\mathrm{est}}(\mathbf{k})$ wherever $g_{xx} > 0$ (exact at $K = |C|$, and an approximate local estimator away from ideality).
  \item \textbf{Test of constant-basis $D_4 \times \{1, \mathcal{T}\}$ symmetries:}
  Evaluating how $(g_{\mu\nu}(\mathbf{k}), \Omega(\mathbf{k}))$ transforms under the $15$ nontrivial rotations, reflections, and time-reversal operations in $D_4 \times \{1, \mathcal{T}\}$ tests whether $H_{\mathrm{TB}}(\mathbf{k})$ admits any symmetry implemented by a momentum-independent orbital unitary $U_g \in U(3)$. On the sampled mesh, the minimum maximum-norm relative discrepancy across all $15$ operations is approximately $84.4\%$ ($84.36\%$), while all nine vortices persist near the shifted $3$-torsion coset $3z_{\mathrm{flex}} \equiv S_0$ [Fig.~\ref{fig:figS1}].
\end{enumerate}

\subsection*{B. Symmetry-Discrepancy Metric, Modulus Estimator, and Simulation Summary}

Wherever $g_{xx}(\mathbf{k}) > 0$, the local estimator of $\tau$ is
\begin{equation}
  \tau_{\mathrm{est}}(\mathbf{k}) \equiv \frac{g_{xy}(\mathbf{k}) + i\sqrt{g_{xx}(\mathbf{k})g_{yy}(\mathbf{k}) - g_{xy}(\mathbf{k})^2}}{g_{xx}(\mathbf{k})},
  \label{eq:tau_extract}
\end{equation}
with reference metric $h_{\mu\nu} = (\mathrm{Im}\,\tau)^{-1}\begin{psmallmatrix} 1 & \mathrm{Re}\,\tau \\ \mathrm{Re}\,\tau & |\tau|^2 \end{psmallmatrix}$ ($\det h = 1$). If a momentum-independent unitary $U_g \in U(3)$ satisfied $U_g H_{\mathrm{TB}}(\mathbf{k}) U_g^\dagger = H_{\mathrm{TB}}(R\mathbf{k})$ ($s=+1$) or $U_g H_{\mathrm{TB}}^*(\mathbf{k}) U_g^\dagger = H_{\mathrm{TB}}(-R\mathbf{k})$ ($s=-1$) for $g = (R, s) \in (D_4 \times \{+1, -1\})\setminus\{(I_2,+1)\}$, the lowest-band quantum geometric tensor would satisfy
\begin{equation}
  g_{\mathrm{metric}}(sR\mathbf{k}) = R\,g_{\mathrm{metric}}(\mathbf{k})\,R^T, \qquad \Omega(sR\mathbf{k}) = s(\det R)\,\Omega(\mathbf{k}).
\end{equation}
On the $90\times 90$ grid, the minimum relative maximum-norm discrepancy $\max\bigl(\|g_{\mathrm{metric}}(sR\cdot) - R g_{\mathrm{metric}} R^T\|_\infty/\|g_{\mathrm{metric}}\|_\infty,\; \|\Omega(sR\cdot) - s(\det R)\Omega\|_\infty/\|\Omega\|_\infty\bigr)$ across all $15$ nontrivial elements is approximately $84.4\%$ ($84.36\%$; $89.8\%$ across pure spatial $D_4\setminus\{I_2\}$ operations; this tests momentum-independent orbital representations in the stated coordinate convention rather than general space-group sewing matrices). Equation~\eqref{eq:tau_extract} yields $\langle\tau_{\mathrm{est}}(\mathbf{k})\rangle = 0.277 + 0.938i$, and Eq.~\eqref{eq:exact_plaquette_vortex} identifies $(n_+, n_-) = (9, 0)$ plaquette vortices near $\mathbf{k}_0 + E_\tau[3]$ [Fig.~\ref{fig:figS1} and Table~\ref{tab:benchmarks}].

\begin{table}[h]
\centering
\caption{Summary of finite-grid short-range tight-binding simulations (evaluated on $160\times 160$ grids for $N=2$, $60\times 60$ for $N=3, C=+2$, $90\times 90$ for $N=3, C=+3$, and $96\times 96$ for $N=4, C=+4$; mean and minimum antipodal overlap shown for $C=+2, N=3$; $R_{\mathrm{cut}}=2$ and $3, 4$ shown for $C=+4, N=4$).}
\label{tab:benchmarks}
{\footnotesize\setlength{\tabcolsep}{2.2pt}
\begin{ruledtabular}
\begin{tabular}{lcccccc}
Model & $R_{\mathrm{cut}}$ & $C$ & \shortstack{Weight\\$K$} & \shortstack{$\max|\Omega|/\langle|\Omega|\rangle$\\(or $\min_{\mathrm{mesh}}\Tr g$)} & \shortstack{Antipodal overlap\\$\langle|\langle u_+|u_-\rangle|\rangle$} & \shortstack{Wronskian vortices\\$(n_+, n_-)$} \\
\hline
$N=2$ variational ($\tau=i$) & $1 \to 4$ & $+1$ & $1.130 \to 1.014$ & $19.0 \to 261.8$ & --- & --- \\
$N=2$ variational ($\tau=i$) & $1 \to 4$ & $-2$ & $2.013 \to \simeq 2.000$ & $1.89 \to 2.19$ & $\simeq 1.00000$ & --- \\
$N=3$ broken-$\mathcal{P}$ ($\tau=i$) & $2$ & $+2$ & $2.031$ & $6.01$ & $0.99998$ ($0.99990$) & --- \\
$N=3$ plane cubic ($\tau=i$) & $2$ & $+3$ & $3.075$ & $\min\Tr g = 0.044$ & --- & $(9, 0)$ near $E_\tau[3]$ \\
$N=3$ oblique ($\tau=0.28+0.92i$) & $2$ & $+3$ & $K_\tau = 3.088$ & $\min\Tr_h g = 0.082$ & --- & $(9, 0)$ near $\mathbf{k}_0+E_\tau[3]$ \\
$N=4$ elliptic quartic ($\tau=i$) & $2$ ($3, 4$) & $+4$ & $4.093$ ($4.030, 4.008$) & $\min\Tr g = 0.129$ ($0.082, 0.070$) & --- & $(16,0)$ [$(19,3), (16,0)$] \\
\end{tabular}
\end{ruledtabular}
}
\end{table}

\section{S6. Arbitrary Chern Magnitude ($d = |C|$): Active Orbital Rank, $d^2$ Wronskian Torsion Divisors, and Active-Complement Splitting}

\subsection*{A. Physical Derivation and Intuition}

We now extend the analysis to an arbitrary nonzero Chern number $C$ ($d = |C| \ge 1$) on an $N$-orbital single-site Bravais lattice.

\textbf{1. Active orbital rank of an ideal Chern-$d$ band ($2 \le r \le \min(N, d)$).}
Consider $\bar{\rho} = \int_{\BZ} P(\mathbf{k})\,\frac{d^2k}{(2\pi)^2}$. Since $\langle v|\bar{\rho}|v\rangle = \int_{\BZ}|\langle v|u(\mathbf{k})\rangle|^2\frac{d^2k}{(2\pi)^2} \ge 0$ vanishes if and only if $\langle v|u(\mathbf{k})\rangle = 0$ throughout $\BZ$, the image $V \equiv \mathrm{im}\,\bar{\rho} \simeq \mathbb{C}^r$ ($r \equiv \mathrm{rank}\,\bar{\rho}$) is the active orbital subspace spanned by the Bloch states, while $N - r$ orthogonal orbital directions decouple. For an ideal band ($K = d$), $r$ equals the number of linearly independent holomorphic sections among $\{s_1(z), \dots, s_N(z)\} \subset H^0(E_\tau, \mathcal{L}_d)$. Because $h^0(\mathcal{L}_d) = d$ and $r = 1$ yields $C = 0$, $r$ must satisfy $2 \le r \le \min(N, d)$. Conversely, for every $d \ge 2$, choosing two sections $s_1, s_2 \in H^0(E_\tau, \mathcal{L}_d)$ without common zeros and adjoining $r - 2$ further linearly independent sections realizes every integer rank $2 \le r \le \min(N, d)$. When $r = d \ge 3$ (a complete band with $d \ge 3$, requiring $N \ge d$; $r = d = 2$ gives the $2{:}1$ cover onto $\CP^1$ with four dark points), $\Phi(\BZ) \hookrightarrow \CP^{d-1}$ embeds as a smooth degree-$d$ elliptic normal curve ($d=3$: plane cubic in $\CP^2$; $d=4$: quartic in $\CP^3$) with $\Tr g(\mathbf{k}) > 0$ everywhere and no state locking between distinct momenta; when $r < d$ (an incomplete band, forced whenever $N < d$), the curve is projected into $\CP^{r-1}$.

\begin{figure}[h]
  \centering
  \includegraphics[width=0.96\textwidth]{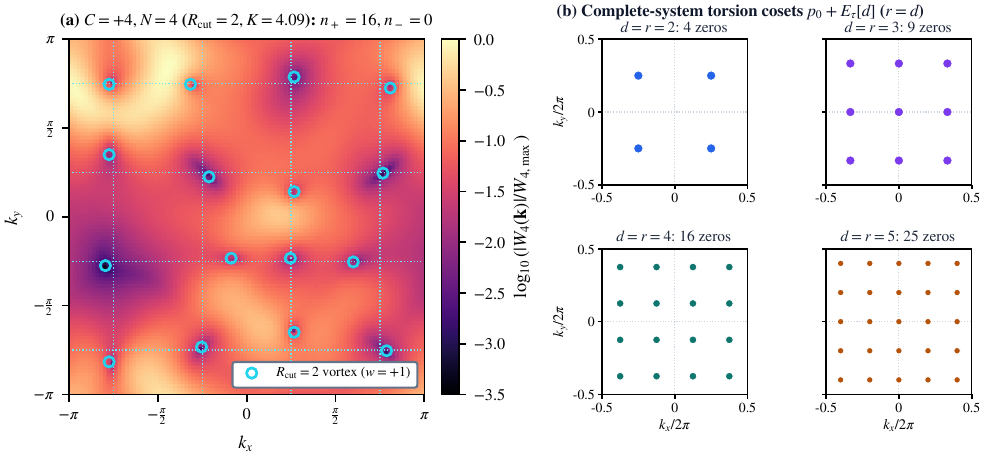}
  \caption{Numerical illustration and analytical cosets for the complete-system $d^2$ Wronskian torsion relation ($r = d \Rightarrow \mathrm{Zeros}(W_d) = p_0 + E_\tau[d]$). (a) Short-range ($R_{\mathrm{cut}} = 2$, $K = 4.093$, $\min_{\mathrm{mesh}}\Tr g = 0.129$) $4$-band tight-binding simulation of an $N = 4, C = +4$ elliptic quartic ($\tau = i$, centered shift $p_0 = (1+i)/8$) on a $96\times 96$ mesh, showing $\log_{10}(|W_4(\mathbf{k})|/W_{4,\max})$ and $(n_+, n_-) = (16, 0)$ plaquette vortices ($w = +1$, cyan circles) near the $4\times 4$ torsion coset $\mathbf{k}_0 + E_\tau[4]$ (dotted cyan lines; at $R_{\mathrm{cut}} = 4$, $K = 4.008$ and all $16$ vortices lie adjacent to the grid intersections). (b) Analytical torsion cosets $p_0 + E_\tau[d]$ in fractional $\BZ$ coordinates $(k_x/2\pi, k_y/2\pi)$ for $d = r = 2, 3, 4, 5$ ($4, 9, 16, 25$ simple positive zeros; optical dark points for $d=2$, higher-order inflection points with $\Tr g > 0$ for $d \ge 3$).}
  \label{fig:figS2}
\end{figure}

\textbf{2. Rank-$r$ chiral Wronskian and the $d^2$ torsion coset at $r = d$.}
Within $V \simeq \mathbb{C}^r$, linear dependence of $\{|u\rangle, D|u\rangle, \dots, D^{r-1}|u\rangle\}$ ($D = \partial_z$ for $C > 0$, $D = \partial_{\bar{z}}$ for $C < 0$) is measured by the $r \times r$ determinant $W_r(\mathbf{k}) = \det(u, Du, \dots, D^{r-1}u)$. Column operations cancel all derivatives of a $U(1)$ gauge phase $\theta(\mathbf{k})$, leaving $W_r \mapsto e^{ir\theta}W_r$, so isolated zeros of $W_r$ satisfy $\sum_j w_j = rC$ (and have total holomorphic multiplicity $rd$ at $K = d$). For a complete band ($r = d$), the zero positions follow from Abel's theorem: a hyperplane in $\CP^{d-1}$ has $d$-fold contact with the elliptic normal curve at $p$ if and only if $dp \equiv S_0 \pmod{\mathbb{Z}+\tau\mathbb{Z}}$. This condition places one simple zero ($w_j = \mathrm{sgn}\,C$) at each of the $d^2$ points of the torsion coset $\mathbf{k}_0 + E_\tau[d]$ spaced by $\mathbf{G}_{1,2}/d$, giving $4, 9, 16, 25$ zeros for $d = 2, 3, 4, 5$ [Fig.~\ref{fig:figS2}].

\textbf{3. Irreducibility of the active $(r-1)$-band complement for $r \ge 3$.}
Within the active $r$-orbital space $V$ ($r \ge 3$, complete or incomplete), the complementary projector $Q(\mathbf{k}) = I_r - P(\mathbf{k})$ carries $C[Q] = -C$ and $K[Q] = d$. If $Q$ admitted a zero-penalty orthogonal splitting $Q = A + B$ ($K[A] + K[B] = d$), the internal coupling block $B(\partial_\mu A)A$ would vanish, so $A$ and $B$ would commute with the projected curvature of $Q$. Because $P$ is rank-$1$ and ideal, that curvature has rank~$1$ away from isolated branch points, implying that one block (say $B$) is independent of momentum ($dB = 0$), yielding a constant inactive orbital orthogonal to $|u(\mathbf{k})\rangle$ throughout $\BZ$ and contradicting $\mathrm{rank}\,\bar{\rho} = r$.

\subsection*{B. Mathematical Formulation and Proof}

Let $d = |C| \ge 1$ on a single-site $N$-state Bravais lattice (for $C < 0$, apply the holomorphic arguments after complex conjugation $z \leftrightarrow \bar{z}$, measuring winding numbers with respect to $dk_x\wedge dk_y > 0$).

\textbf{1. Active Orbital Rank Relation ($2 \le r \le \min(N, d)$).}
Since $\langle v|\bar{\rho}|v\rangle = \int_{\BZ}|\langle v|u(\mathbf{k})\rangle|^2\frac{d^2k}{(2\pi)^2}$ and $|u(\mathbf{k})\rangle$ is continuous, $\ker\bar{\rho} = \{v \in \mathbb{C}^N : \langle v|u(\mathbf{k})\rangle = 0\;\forall\mathbf{k}\in\BZ\}$. Thus $V = \mathrm{im}\,\bar{\rho}$ is the fixed span of all Bloch states and $r = \mathrm{rank}\,\bar{\rho} = \dim_{\mathbb{C}}\mathrm{span}\{s_1,\dots,s_N\}$ for any ideal band $|u\rangle = s/\|s\|$ ($s_\alpha \in H^0(E_\tau, \mathcal{L}_d)$). Equation~(3) gives $r \le \min(N, d)$, and $r \ge 2$ since $r = 1$ gives $C = 0$ ($d = 1$ has $h^0(\mathcal{L}_1) = 1$, excluding $r \ge 2$). Conversely, for any $d \ge 2$ and $\mathcal{L}_d \in \Pic^d(E_\tau)$, $h^0(\mathcal{L}_d(-p)) = d - 1 < d = h^0(\mathcal{L}_d)$ for every $p \in E_\tau$, so $\mathcal{L}_d$ is globally generated. Choosing $s_1 \in H^0(E_\tau, \mathcal{L}_d)\setminus\{0\}$ and $s_2 \in H^0(E_\tau, \mathcal{L}_d) \setminus \bigcup_{p \in \mathrm{Zero}(s_1)} H^0(E_\tau, \mathcal{L}_d(-p))$ gives two linearly independent sections without common zeros. Extending $\{s_1, s_2\}$ to $r$ linearly independent sections ($2 \le r \le \min(N, d)$) and setting the remaining $N - r$ components to zero defines a smooth base-point-free morphism $\Phi: E_\tau \to \CP^{N-1}$ with $K = d$, $\mathrm{rank}\,\bar{\rho} = r$, and gapped flattened Hamiltonian $H = I_N - 2P$ (without claiming finite hopping range). When $N > d$ and $\sup_{\mathbf{k}}\Tr_h g_{P_n} \le M$, Lemma~S2 implies $\mathrm{dist}_{C^0}(P_n, \mathcal{M}_{\mathrm{hol},d}) \to 0$ as $K[P_n] \to d$, so the $N - d$ smallest eigenvalues of $\bar{\rho}_n$ tend to $0$.

\textbf{2. Rank-$r$ Chiral Wronskian, $rd$ Zero Multiplicity, and Complete-System $d^2$ Torsion Coset.}
In a fixed orthonormal basis of $V$ ($r \ge 2$), with $D = \partial_z$ ($C > 0$) or $\partial_{\bar{z}}$ ($C < 0$), $W_r(\mathbf{k}) = \det(u, Du, \dots, D^{r-1}u)$ transforms under $u \mapsto e^{i\theta}u$ as $W_r \mapsto e^{ir\theta} W_r$ (a change of orthonormal basis of $V$ multiplies $W_r$ by a constant phase). Away from its zeros, $d(d\arg W_r - rA) = -r\Omega\,dk_x\wedge dk_y$, and Stokes' theorem around isolated zeros gives
\begin{equation}
  \sum_j w_j = rC.
\end{equation}
At $K = d$ ($C = +d > 0$, $u = s/\|s\|$), $W_r = \|s\|^{-r}\widetilde{W}_r$ with $\widetilde{W}_r \equiv \det(s, \partial_z s, \dots, \partial_z^{r-1}s) \in H^0(E_\tau, \mathcal{L}_d^{\otimes r})$ since $K_{E_\tau} \simeq \mathcal{O}_{E_\tau}$. Linear independence of $\{s_1,\dots,s_r\}$ provides at each $p \in E_\tau$ an adapted basis with vanishing orders $0 = a_0 < a_1 < \dots < a_{r-1}$; the leading Wronskian coefficient is proportional to $\prod_{0\le i < j < r}(a_j - a_i) \neq 0$, giving $\widetilde{W}_r \not\equiv 0$ and [Hulek, Ast\'erisque \textbf{137} (1986); Cotterill and Garay L\'opez, Mat.\ Contemp.\ \textbf{47}, 73 (2020); Liu \emph{et al.}, Phys.\ Rev.\ X \textbf{15}, 031019 (2025)]
\begin{equation}
  \operatorname{ord}_p W_r = \sum_{j=0}^{r-1} (a_j - j) \;\ge\; 0, \qquad \sum_{p\in E_\tau} \operatorname{ord}_p W_r = \deg(\mathcal{L}_d^{\otimes r}) = rd
  \label{eq:general_vanishing}
\end{equation}
($n_- = 0$ for $C > 0$; for incomplete systems $r < d$, zero positions and multiplicities depend on the subspace $V \subset H^0(E_\tau, \mathcal{L}_d)$).

For a complete system ($r = d \ge 2$), Riemann--Roch determines the vanishing-order filtration at each $p \in E_\tau$ [cf.\ also Lemma~1 of Hashimoto, Mera, and Ozawa, J.\ Geom.\ Phys.\ \textbf{230}, 105969 (2026) on higher-order osculation of complete-system harmonic maps]:
\begin{equation}
  h^0\bigl(\mathcal{L}_d(-mp)\bigr) = \begin{cases}
    d - m, & 0 \le m < d, \\
    1, & m = d \text{ and } \mathcal{L}_d \simeq \mathcal{O}_{E_\tau}(dp), \\
    0, & m = d \text{ and } \mathcal{L}_d \not\simeq \mathcal{O}_{E_\tau}(dp), \text{ or } m > d,
  \end{cases}
\end{equation}
because a degree-$0$ line bundle $\mathcal{L}_d(-dp)$ has a nonzero global section if and only if it is trivial. Thus $(a_0, \dots, a_{d-1}) = (0, 1, \dots, d-1)$ ($\operatorname{ord}_p W_d = 0$) away from $\{p \in E_\tau : \mathcal{L}_d \simeq \mathcal{O}(dp)\}$, where $(a_0, \dots, a_{d-1}) = (0, 1, \dots, d-2, d)$ gives $\operatorname{ord}_p W_d = 1$. By Abel's theorem, $\mathcal{L}_d \simeq \mathcal{O}(dp) \Longleftrightarrow dp \equiv S_0 \pmod{\mathbb{Z}+\tau\mathbb{Z}}$; since $[d]: E_\tau \to E_\tau$ is an unramified isogeny of degree $d^2$, $\mathrm{Zeros}(W_d) = p_0 + E_\tau[d]$ ($dp_0 \equiv S_0$) consists of $d^2$ simple zeros of winding $\mathrm{sgn}\,C$. For $d \ge 3$, $h^0(\mathcal{L}_d(-p-q)) = d - 2$ for all $p, q \in E_\tau$ (including $p = q$) implies very-ampleness, so $\Phi: E_\tau \hookrightarrow \CP^{d-1}$ is an injective immersion ($\Tr_h g > 0$ everywhere, excluding $P(\mathbf{k}_1) = P(\mathbf{k}_2)$ for $\mathbf{k}_1 \neq \mathbf{k}_2$). Torsion translations $t_a$ ($a \in E_\tau[d]$) satisfy $t_a^*\mathcal{L}_d \simeq \mathcal{L}_d$ and induce a projective linear (theta-group) equivariance on $\CP(H^0(E_\tau,\mathcal{L}_d)^*)$, which need not be unitary in the orbital inner product and implies neither point-group symmetry nor energy degeneracy.

\emph{Perturbative persistence, active-plane projection, and discrete mesh winding.} Since each zero of $W_d$ is simple with invertible real Jacobian, a sufficiently small $C^r$ projector perturbation within $V$ yields a $C^1$-small perturbation of $W_r$, preserving the $d^2$ simple zeros and their signs in disjoint disks [intermediate Fourier cutoffs with larger $C^r$ deviation can nucleate canceling $\pm 1$ pairs while keeping $\sum_j w_j = rC$, as in the $N=4, C=+4$ model where $R_{\mathrm{cut}}=2$ ($K=4.093$) and $R_{\mathrm{cut}}=4$ ($K=4.008$) give $(16,0)$ whereas $R_{\mathrm{cut}}=3$ ($K=4.030$) gives $(19,3)$]. When a perturbation activates additional orbitals ($N > r$), projecting onto the reference active subspace via $\Pi_V u' / \|\Pi_V u'\|$ (defined wherever $\|\Pi_V u'\| > 0$, automatic for small $C^0$ perturbations) yields a plane-relative diagnostic with total index $rC$. On an admissible mesh, replacing $[U_\mu(\mathbf{k})^*]^3 \to [U_\mu(\mathbf{k})^*]^r$ and $3F_\square \to rF_\square$ in Eqs.~\eqref{eq:covariant_link}--\eqref{eq:exact_plaquette_vortex} gives integers $w_\square = (2\pi)^{-1}(\sum_{\partial\square}\Delta\Phi_\ell + rF_\square) \in \mathbb{Z}$ obeying $\sum_{\square\in\BZ} w_\square = r C_{\mathrm{mesh}}$.

\textbf{3. Mumford Stability of Complete Quotients and Irreducibility of Active Complements.}
For a complete ideal system ($r = d \ge 3$, $C = +d$), $\mathcal{Q} = \mathcal{O}_{E_\tau}^{\oplus d}/\mathcal{L}_d^\vee$ has rank $d-1$, degree $d$, determinant $\mathcal{L}_d$, and slope $\mu(\mathcal{Q}) = d/(d-1)$. Any proper nonzero locally free quotient $\mathcal{F}$ of $\mathcal{Q}$ of rank $q$ ($1 \le q < d-1$) is globally generated via $\mathcal{O}_{E_\tau}^{\oplus d} \twoheadrightarrow \mathcal{Q} \twoheadrightarrow \mathcal{F}$, and linear independence of $\{s_1,\dots,s_d\}$ excludes any nonzero map $\mathcal{F} \to \mathcal{O}_{E_\tau}$, so $h^0(\mathcal{F}^\vee) = 0$. Serre duality on $E_\tau$ gives $h^1(\mathcal{F}) = h^0(\mathcal{F}^\vee) = 0$ and $h^0(\mathcal{F}) = \deg\mathcal{F}$. Global generation implies $h^0(\mathcal{F}) \ge q$, with equality excluded since $\mathcal{O}_{E_\tau}^{\oplus q} \xrightarrow{\sim} \mathcal{F}$ would contradict $h^0(\mathcal{F}^\vee) = 0$. Thus $\deg\mathcal{F} \ge q + 1$ and $\mu(\mathcal{F}) \ge 1 + \frac{1}{q} > 1 + \frac{1}{d-1} = \mu(\mathcal{Q})$, proving strict Mumford stability of $\mathcal{Q}$ (unique up to isomorphism for determinant $\mathcal{L}_d$ since $\gcd(d-1,d) = 1$). Irreducibility and a positive splitting penalty also hold for incomplete systems ($3 \le r < d$):

\textbf{Theorem S6 (Irreducibility and Splitting Penalty Without a Pointwise Metric Bound for Active Complements $r \ge 3$).} \emph{Let $P$ be an ideal nonconstant rank-$1$ projector, linearly full in its active orbital space $V \simeq \mathbb{C}^r$ with $r \ge 3$, Chern number $C$, and $d = |C|$. The projected connection $\nabla^Q = Q\circ d$ on $Q = I_r - P$ ($C[Q] = -C$, $K[Q] = d$) has no nontrivial orthogonal parallel splitting. Without assuming a pointwise upper bound on subband metrics, there exist $\delta(P, h) > 0$ and $\Delta(P, h) > 0$ such that every nontrivial smooth orthogonal splitting $Q' = A + B$ in $V$ into positive ranks ($r_A, r_B \ge 1$) with $\|Q' - Q\|_{L^2(\BZ)} < \delta(P, h)$ and $C[Q'] = -C$ satisfies $K[A] + K[B] \ge d + \Delta(P, h)$ [and similarly for splittings into more than two positive-rank subbands; if $N > r$, $I_N - P$ also contains a constant inactive rank-$(N-r)$ block that splits off at zero cost].}

\emph{Proof.} With a local unit lift $u$ of $P$ and $v_\mu \equiv Q\partial_\mu u$, ideality gives $v_y = \tau v_x$ ($C > 0$) or $v_y = \bar{\tau} v_x$ ($C < 0$), so the curvature of $\nabla^Q = Q\circ d$ on $\mathrm{im}\,Q$ is
\begin{equation}
  F_{xy}^Q = Q[\partial_x Q, \partial_y Q]Q = v_x v_y^\dagger - v_y v_x^\dagger = -2i\,\mathrm{sgn}(C)(\mathrm{Im}\,\tau)\,v_x v_x^\dagger.
\end{equation}
Since $P$ is nonconstant holomorphic (or anti-holomorphic) on compact $E_\tau$, $\mathcal{B} = \{v_x = 0\}$ is finite and $E_\tau \setminus \mathcal{B}$ is connected. Any nontrivial orthogonal parallel splitting $Q = A + B$ ($Q(dA)Q = Q(dB)Q = 0$) commutes with $F_{xy}^Q$; since $\mathrm{rank}\,F_{xy}^Q = 1$ on $E_\tau \setminus \mathcal{B}$, $\mathbb{C}v_x$ lies wholly in $\mathrm{im}\,A$ or wholly in $\mathrm{im}\,B$ globally on $E_\tau \setminus \mathcal{B}$ and everywhere by continuity. Assuming $Bv_x = Bv_y = 0$ (and $Bu = 0$), $\partial_\mu Q = -(v_\mu u^\dagger + u v_\mu^\dagger)$ gives $(dQ)B = B(dQ) = 0$, and differentiating $QB = B = BQ$ with $Q(dB)Q = 0$ yields $dB = (dQ)B + B(dQ) = 0$. Hence $B$ is a nonzero constant projector orthogonal to $P(\mathbf{k})$ everywhere, contradicting linear fullness in $V$. Because Eq.~\eqref{eq:internal_metric} holds for arbitrary positive ranks $r_A, r_B \ge 1$ [writing $K[A] + K[B] - d = (K[A] + K[B] - K[Q']) + (K[Q'] - d)$ separates inter-subband transition-dipole nonadditivity $K[A] + K[B] - K[Q'] \ge 0$ from the subspace defect $K[Q'] - d \ge 0$], assuming $Q_n = A_n + B_n \to Q$ in $L^2$ with $C[Q_n] = -C$ and $K[A_n] + K[B_n] \to d$ repeats the Rellich compactness and linear bootstrap argument of Eq.~\eqref{eq:parallel_limit} (on a constant-rank subsequence) to produce a smooth nontrivial orthogonal parallel splitting $Q = A + B$, a contradiction. Grouping multi-subband splittings inductively into two blocks yields the same bound $d + \Delta(P,h)$ for any number of positive-rank active subbands. $\square$


\begin{thebibliography}{0}%
\makeatletter
\providecommand \@ifxundefined [1]{%
 \@ifx{#1\undefined}
}%
\providecommand \@ifnum [1]{%
 \ifnum #1\expandafter \@firstoftwo
 \else \expandafter \@secondoftwo
 \fi
}%
\providecommand \@ifx [1]{%
 \ifx #1\expandafter \@firstoftwo
 \else \expandafter \@secondoftwo
 \fi
}%
\providecommand \natexlab [1]{#1}%
\providecommand \enquote  [1]{``#1''}%
\providecommand \bibnamefont  [1]{#1}%
\providecommand \bibfnamefont [1]{#1}%
\providecommand \citenamefont [1]{#1}%
\providecommand \href@noop [0]{\@secondoftwo}%
\providecommand \href [0]{\begingroup \@sanitize@url \@href}%
\providecommand \@href[1]{\@@startlink{#1}\@@href}%
\providecommand \@@href[1]{\endgroup#1\@@endlink}%
\providecommand \@sanitize@url [0]{\catcode `\\12\catcode `\$12\catcode `\&12\catcode `\#12\catcode `\^12\catcode `\_12\catcode `\%12\relax}%
\providecommand \@@startlink[1]{}%
\providecommand \@@endlink[0]{}%
\providecommand \url  [0]{\begingroup\@sanitize@url \@url }%
\providecommand \@url [1]{\endgroup\@href {#1}{\urlprefix }}%
\providecommand \urlprefix  [0]{URL }%
\providecommand \Eprint [0]{\href }%
\providecommand \doibase [0]{https://doi.org/}%
\providecommand \selectlanguage [0]{\@gobble}%
\providecommand \bibinfo  [0]{\@secondoftwo}%
\providecommand \bibfield  [0]{\@secondoftwo}%
\providecommand \translation [1]{[#1]}%
\providecommand \BibitemOpen [0]{}%
\providecommand \bibitemStop [0]{}%
\providecommand \bibitemNoStop [0]{.\EOS\space}%
\providecommand \EOS [0]{\spacefactor3000\relax}%
\providecommand \BibitemShut  [1]{\csname bibitem#1\endcsname}%
\let\auto@bib@innerbib\@empty
\end{thebibliography}%


\begin{thebibliography}{99}
\bibitem{Hasan2010} M. Z. Hasan and C. L. Kane, Rev. Mod. Phys. \textbf{82}, 3045 (2010).
\bibitem{Qi2011} X.-L. Qi and S.-C. Zhang, Rev. Mod. Phys. \textbf{83}, 1057 (2011).
\bibitem{Provost1980} J. P. Provost and G. Vallee, Commun. Math. Phys. \textbf{76}, 289 (1980).
\bibitem{Marzari1997} N. Marzari and D. Vanderbilt, Phys. Rev. B \textbf{56}, 12847 (1997).
\bibitem{Souza2000} I. Souza, T. Wilkens, and R. M. Martin, Phys. Rev. B \textbf{62}, 1666 (2000).
\bibitem{Torma2022} P. T\"orm\"a, S. Peotta, and B. A. Bernevig, Nat. Rev. Phys. \textbf{4}, 528 (2022).
\bibitem{Onishi2024} Y. Onishi and L. Fu, Phys. Rev. X \textbf{14}, 011052 (2024).
\bibitem{Roy2014} R. Roy, Phys. Rev. B \textbf{90}, 165139 (2014).
\bibitem{Claassen2015} M. Claassen, C. H. Lee, R. Thomale, X.-L. Qi, and T. P. Devereaux, Phys. Rev. Lett. \textbf{114}, 236802 (2015).
\bibitem{Wang2021} J. Wang, J. Cano, A. J. Millis, Z. Liu, and B. Yang, Phys. Rev. Lett. \textbf{127}, 246403 (2021).
\bibitem{Mera2021a} B. Mera and T. Ozawa, Phys. Rev. B \textbf{104}, 045104 (2021).
\bibitem{Mera2021b} B. Mera and T. Ozawa, Phys. Rev. B \textbf{104}, 115160 (2021).
\bibitem{Mera2024} B. Mera and T. Ozawa, Phys. Rev. Res. \textbf{6}, 033238 (2024).
\bibitem{Ledwith2022} P. J. Ledwith, A. Vishwanath, and E. Khalaf, Phys. Rev. Lett. \textbf{128}, 176404 (2022).
\bibitem{Ledwith2023} P. J. Ledwith, A. Vishwanath, and D. E. Parker, Phys. Rev. B \textbf{108}, 205144 (2023).
\bibitem{Liu2025} Z. Liu, B. Mera, M. Fujimoto, T. Ozawa, and J. Wang, Phys. Rev. X \textbf{15}, 031019 (2025).
\bibitem{Bouhon2023} A. Bouhon, A. Timmel, and R.-J. Slager, arXiv:2303.02180.
\bibitem{Jankowski2025} W. J. Jankowski, A. S. Morris, A. Bouhon, F. N. \"Unal, and R.-J. Slager, Phys. Rev. B \textbf{111}, L081103 (2025).
\bibitem{Hashimoto2026} Y. Hashimoto, B. Mera, and T. Ozawa, J. Geom. Phys. \textbf{230}, 105969 (2026).
\bibitem{Zhao2026} L. Zhao, Y. Ge, S. Ryu, and J. Yu, arXiv:2607.20624.
\bibitem{Wu2016} Z. Wu, L. Zhang, W. Sun, X.-T. Xu, B.-Z. Wang, S.-C. Ji, Y. Deng, S. Chen, X.-J. Liu, and J.-W. Pan, Science \textbf{354}, 83 (2016).
\bibitem{Yi2023} C.-R. Yi, J. Yu, H. Yuan, R.-H. Jiao, Y.-M. Yang, X. Jiang, J.-Y. Zhang, S. Chen, and J.-W. Pan, Phys. Rev. Res. \textbf{5}, L032016 (2023).
\bibitem{Gianfrate2020} A. Gianfrate, O. Bleu, L. Dominici, V. Ardizzone, M. De Giorgi, D. Ballarini, G. Lerario, K. W. West, L. N. Pfeiffer, D. D. Solnyshkov, D. Sanvitto, and G. Malpuech, Nature \textbf{578}, 381 (2020).
\bibitem{Yin2020} X. Yin, J. Jin, M. Solja\v{c}i\'c, C. Peng, and B. Zhen, Nature \textbf{580}, 467 (2020).
\bibitem{Hulek1986} K. Hulek, \emph{Projective Geometry of Elliptic Curves}, Ast\'erisque \textbf{137} (1986).
\bibitem{Atiyah1957} M. F. Atiyah, Proc. London Math. Soc. \textbf{7}, 414 (1957).
\bibitem{GriffithsHarris} P. Griffiths and J. Harris, \emph{Principles of Algebraic Geometry} (Wiley, New York, 1978).
\bibitem{SuppMat} See Supplemental Material (appended below, Secs.~S1--S6) for the Physics--Mathematics Dictionary, physical derivations (Part~A) and mathematical proofs (Part~B) of Theorems~S1--S6 (including bounded-metric Morse--Bott stability, lattice Wronskian identities~\cite{Fukui2005}, Grassmannian subband-splitting bounds without a pointwise metric cap, and general-$|C|$ rank, $d^2$ torsion-vortex, and irreducibility results), oblique-$\tau$ benchmarks (Fig.~S1), and $d=4$ quartic simulations (Fig.~S2).
\bibitem{Fukui2005} T. Fukui, Y. Hatsugai, and H. Suzuki, J. Phys. Soc. Jpn. \textbf{74}, 1674 (2005).
\bibitem{EellsWood1976} J. Eells and J. C. Wood, Topology \textbf{15}, 263 (1976).
\bibitem{SacksUhlenbeck1981} J. Sacks and K. Uhlenbeck, Ann. Math. \textbf{113}, 1 (1981).
\bibitem{Ahn2022} J. Ahn, G.-Y. Guo, N. Nagaosa, and A. Vishwanath, Nat. Phys. \textbf{18}, 290 (2022).
\bibitem{Cotterill2020} E. Cotterill and C. Garay L\'opez, Mat. Contemp. \textbf{47}, 73 (2020), arXiv:1903.03222.
\bibitem{MeraMitscherling2022} B. Mera and J. Mitscherling, Phys. Rev. B \textbf{106}, 165133 (2022).
\bibitem{DataRepo} Y. Imai, \emph{Simulation and Figure-Generation Code for ``Beyond Chern Numbers: Algebro-Geometric Rigidity of Bloch Wavefunctions''}, Zenodo (2027), \url{https://doi.org/10.5281/zenodo.25888103}; GitHub repository, \url{https://github.com/YusukeImai1118/Algebro-Geometric-Insulators}.
\end{thebibliography}
\end{document}